\documentclass[a4paper,fleqn]{cas-dc}

\usepackage[numbers]{natbib}
\usepackage{amsmath,amsfonts,amssymb}
\usepackage{makecell}
\usepackage{mathrsfs}
\usepackage{algorithmic}
\usepackage{algorithm}
\usepackage{array}
\usepackage{booktabs}
\usepackage{bm}
\usepackage{textcomp}
\usepackage{url}
\usepackage{verbatim}
\usepackage{threeparttable}
\usepackage{multirow}
\usepackage{amsthm}
\usepackage{caption}
\usepackage{subcaption}
\usepackage{graphicx}
\usepackage{tabularx}
\usepackage{placeins}
\usepackage{float}
\usepackage[dvipsnames]{xcolor}
\usepackage{hyperref}

\graphicspath{{./}{./figures/}}

\makeatletter
\providecommand{\insert@pcolumn}{}
\makeatother

\newcommand{\Hbrep}{\mathbf{H}_{\text{brep}}}
\newcommand{\Hmesh}{\mathbf{H}_{\text{mesh}}}
\newcommand{\Haug}{\mathbf{H}_{\text{aug}}}

\newcommand{\Ppred}{\mathcal{P}_{\text{pred}}}
\newcommand{\Pgt}{\mathcal{P}_{\text{gt}}}

\newtheorem{remark}{Remark}

\begin{document}
\setlength{\abovecaptionskip}{4pt}
\setlength{\belowcaptionskip}{0pt}
\setlength{\textfloatsep}{10pt plus 2pt minus 2pt}
\setlength{\floatsep}{8pt plus 2pt minus 2pt}
\setlength{\intextsep}{8pt plus 2pt minus 2pt}
\setlength{\emergencystretch}{1.5em}
\let\WriteBookmarks\relax
\def\floatpagepagefraction{1}
\def\textpagefraction{.001}

\shorttitle{VeriReconFormer}


\title[mode = title]{VeriReconFormer: Primitive--Feature Decoupling with Explicit Topology and Length for B-Rep to CAD Sequence Reconstruction on the VeriBRep Dataset}

\tnotemark[1]
\tnotetext[1]{This work was supported in part by the National Natural Science
Foundation of China under Grants 62406062 and 62276055, in part by the China
Postdoctoral Science Foundation under Grant 2025M783078, in part by the
Fundamental Research Funds for the Central Universities under Grants
ZYGX2024XJ038 and ZYGX2025YGLH001, in part by the Sichuan Provincial Major
Science and Technology Project under Grant 2024ZDZX0012, in part by the
Science and Technology Major Project of the Science and Technology Program
of the Xizang Autonomous Region under Grant XZ202601ZD0010, and in part by
the Science and Technology Program of the Tibet Autonomous Region under
Grant XZ202502JD0039.}

\author[1,2,3,4]{Xiangxiang Wang}
\ead{xxwang@uestc.edu.cn}

\author[1]{Jun Liu}
\ead{jliu4689182@gmail.com}

\author[5]{Xun Cheng}
\ead{chengxun@poissonsoft.com}

\author[1,2,3]{Yongbin Yu}
\cormark[1]
\ead{ybyu@uestc.edu.cn}

\author[1]{Kaiyi Xue}
\ead{zstar1118@gmail.com}

\author[1]{Jingye Cai}
\ead{jycai@uestc.edu.cn}

\affiliation[1]{organization={School of Information and Software Engineering, University of Electronic Science and Technology of China},
  city={Chengdu}, postcode={610054}, state={Sichuan}, country={China}}
\affiliation[2]{organization={Intelligent Digital Media Technology Key Laboratory of Sichuan Province, University of Electronic Science and Technology of China},
  city={Chengdu}, postcode={610054}, state={Sichuan}, country={China}}
\affiliation[3]{organization={National Key Laboratory on Blind Signal Processing},
  city={Chengdu}, postcode={610041}, state={Sichuan}, country={China}}
\affiliation[4]{organization={Tibetan Language Intelligence National Key Laboratory, Qinghai Normal University},
  city={Xining}, postcode={810008}, state={Qinghai}, country={China}}
\affiliation[5]{organization={Shenzhen Poisson Software Technologies Co., Ltd.},
  city={Shenzhen}, postcode={518129}, state={Guangdong}, country={China}}

\cortext[1]{Corresponding author}

\begin{abstract}
Recovering a parametric CAD model from its boundary representation means inferring
the sequence of modelling operations behind a shape that stores only its final
geometry, and that sequence is what makes a model editable rather than merely
viewable. Recent sequence generators produce such operations, yet three
properties of the problem are left for the network to learn on its own: the
topological structure that ought to constrain which faces attend to which, the
separation of scales between macroscopic primitives and microscopic features, and
the length of the sequence.
This paper presents VeriReconFormer, which makes these three properties explicit
rather than learned. BRepFormer injects four geometric biases into the attention scores of a
graph-guided transformer: topological distance, Euclidean distance, normal-vector
angle and edge convexity. It pairs them with a mesh-space modality that is independent
of the topological graph, aligned to the B-Rep features through gated early
fusion and cross-attentive late fusion. An asymmetric projection head trained
with a margin-relaxed decorrelation loss then turns the separation of scales into
an architectural constraint rather than an emergent property. SeqDecoder decodes
every position in parallel from learnable queries, so no step depends on its
predecessor, and selects the parameter space of each step through a soft-gated
bias on the predicted command. A dedicated length head supplies the terminal
position as a supervised target; over-generation falls from 24.10\% to 0.18\% on
the 300K subset and to 0.04\% at one million, with command accuracy and geometric
quality unchanged.
On the one million pairs of VeriBRep, VeriReconFormer outperforms Brep2Seq and UV-Net on all
seven metrics, raising Feature parameter accuracy from 69.52\% to 80.81\% and
reaching an exact command-sequence match of 93.61\% and a volumetric IoU of 0.8158.
\end{abstract}

\begin{keywords}
CAD sequence reconstruction\sep
Boundary representation\sep
Cross-modal fusion\sep
Geometric attention prior\sep
Sequence length prediction\sep
Closed-loop verified dataset
\end{keywords}

\maketitle
\flushbottom

\section{Introduction}\label{sec:intro}

Much of engineering design is reuse rather than invention. A new part is usually
a variant of an existing one, with a bore widened, a pocket deepened or a rib
added, and producing it consists of reopening an old model and changing a
few parameters. Downstream tools assume the same property: generative design,
simulation-driven optimisation and manufacturability checking all consume a
parametric model and hand back one that has to be edited again. None of this is
possible when a model survives only as its final shape.

Most industrial parts are archived as boundary representations, a format that
records the final surfaces and nothing about how they were produced. Such a file
can be measured, simulated and manufactured, but not edited: changing one hole
diameter or pocket depth means rebuilding the part by hand, because the operations
that would normally be adjusted are gone. Recovering them turns a fixed shape into
a program, each step naming an operation type and carrying the parameters that fix
its geometry, and a program can be replayed, reordered and edited. The recovery
differs from predicting an implicit field or a point cloud, because the output is
a program rather than a shape, with a length, an order, and a type and parameter
vector for every position~\citep{wu2021deepcad,xu2022skexgen}.

Point-based networks learn from sampled geometry~\citep{qi2017pointnet2}, and
RenCAD predicts editable modelling sequences from point clouds~\citep{lu2026rencad}.
BRepNet and UV-Net learn directly from B-Rep geometry and
connectivity~\citep{lambourne2021brepnet,jayaraman2021uvnet}. Recent work has
used diffusion models to generate B-Rep geometry and
topology~\citep{sun2026tgdiff,ying2026unibrep,qin2026brepgd}. Other approaches
generate executable CAD programs with language models~\citep{yuan2026mindcad,ataei2026zerotocad}.
For B-Rep to sequence reconstruction, we focus on three properties. The first is the
topological structure: a B-Rep is a discrete graph laid over continuous surface
geometry. Recent graph attention methods use this structure to recognise
machining features on free-form surfaces~\citep{wang2026aagatnet}. For sequence
reconstruction, we use pairwise topological and geometric relations to guide
global attention over B-Rep faces. The second is the separation
of scales: direct B-Rep generators such as BrepGen and BRep-AR model boundary
entities~\citep{xu2024brepgen,qin2026brepar}. When recovering a construction
sequence, we distinguish base primitives that establish the overall shape from
machining features that modify local regions. The third is sequence length.
Autoregressive methods generate B-Rep tokens or CAD commands
sequentially~\citep{li2026breparg,qi2026pointercad}. Our parallel decoder
predicts where the sequence ends through a separate length head.

Each of the three has been addressed somewhere in isolation, as a bias in an
encoder, a term in a loss, or a token in a decoder. What is missing is a generator
in which all three are explicit at once, with a design that lets the contribution
of each be separated from the rest.

This paper introduces VeriReconFormer, which turns each of the three into an
explicit mechanism rather than a property the network is left to learn.
BRepFormer
writes the topological structure into the attention operator: four geometric
biases taken from topological distance, Euclidean distance, normal-vector
angle and edge convexity are added to the attention scores, and a triangle mesh
gives each face an absolute position, so topology and geometry act through the
same weights. An asymmetric projection head at the encoder output separates
primitive from feature representations, so that the two scales occupy separate
streams instead of competing in one. SeqDecoder makes the length a predicted
quantity: a dedicated head fixes the end-of-sequence position, and a soft-gated
bias conditions parameter prediction over 29 operation types on the predicted
command. Letting each of the three be measured also requires training pairs whose
sequence actually rebuilds its source solid, so the model is trained and
evaluated on VeriBRep, the closed-loop verified dataset released with this paper.

VeriReconFormer is compared with Brep2Seq and UV-Net on VeriBRep and evaluated
in zero-shot transfer to two external datasets. The contributions are:

\begin{itemize}
\item \textbf{Geometry-aware primitive--feature decoupling.} To recover geometric
relations obscured by flattening the B-Rep graph and prevent one scale from
dominating the shared representation, we develop a geometry-guided attention
encoder and a dual-stream module that separates primitives from machining features.

\item \textbf{Length-aware decoding.} To address over-generation in parallel
decoding, we implement a length prediction module that sets the end-of-sequence
position for the primitive and feature streams independently.

\item \textbf{VeriBRep dataset.} To address the lack of paired B-Rep models and
geometrically verified modelling sequences, we introduce VeriBRep. A closed-loop
verification pipeline executes each sequence and retains pairs whose
reconstructions match their source solids.
\end{itemize}

Section~\ref{sec:related} reviews related work, Section~\ref{sec:method} details
the architecture and the data pipeline, Section~\ref{sec:experiments} reports
experiments, and Section~\ref{sec:conclusion} concludes.

\section{Related Work}\label{sec:related}

This section reviews three lines of work: deep learning over B-Rep and 3D CAD
models, CAD sequence generation and program synthesis, and 3D representation
learning with decorrelation regularization.

\subsection{Deep Learning for B-Rep and 3D CAD Models}

BRepNet and UV-Net extract features directly from the topological entities of a
B-Rep~\citep{lambourne2021brepnet,jayaraman2021uvnet}.

Recent generative work has advanced rapidly. DTGBrepGen decouples topology from
geometry in a two-stage generation and attains high geometric
validity~\citep{li2025dtgbrepgen}, a separation that TG-Diff carries into the
diffusion process by denoising the two with coupled
networks~\citep{sun2026tgdiff}, and that UniBRep relaxes by learning one unified
representation for both~\citep{ying2026unibrep}. GraphBRep represents inter-face topology as
an undirected weighted graph and generates it with a graph diffusion model,
markedly reducing training and inference cost~\citep{lai2026graphbrep}.
BRep-GD uses a graph diffusion model to generate faces and their connections in
stages~\citep{qin2026brepgd}. Split-and-Fit converts
B-Rep reconstruction into structure-aware spatial partitioning through a
Voronoi decomposition and shows stronger topological consistency on noisy
point clouds~\citep{liu2024splitandfit}.

For B-Rep understanding, the Boundary Representation Transformer encodes
surface geometry with B\'ezier patches and uses topological context to form
tokens for attention~\citep{zou2025brt}. EMD-GNN uses separate mesh and B-Rep
graphs to recognise interacting machining features~\citep{su2026emdgnn}.
For sequence recovery, VeriReconFormer uses pairwise topological and geometric
biases in global face attention and projects the resulting representations into
streams for base primitives and machining features.

\subsection{CAD Sequence Generation and Program Synthesis}

Recovering parametric modelling instructions that carry design intent from a mesh
or an image is a leading topic in CAD program synthesis, and recent work builds on
DeepCAD and the Fusion 360 Gallery~\citep{wu2021deepcad,willis2021fusion360}.
eCAD-Net~\citep{zhang2025ecadnet} predicts sketch--extrude sequences from B-Rep
graphs and refines the predicted parameters by matching features against the
input solid. CADCL~\citep{liang2025cadcl} also maps B-Reps to parametric sequences, using
contrastive alignment between geometry and sequence embeddings. It evaluates
on DeepCAD and WHUCAD, while our main evaluation uses VeriBRep and its
primitive--feature command vocabulary.
Within the autoregressive line, BrepARG generates over a holistic B-Rep token
sequence~\citep{li2026breparg}, Pointer-CAD adds a pointer mechanism that aligns
commands with B-Rep edges and faces~\citep{qi2026pointercad}. RLCAD learns to
recover CAD commands from a B-Rep in a reinforcement learning environment that
supports both extrusion and revolution~\citep{yin2026rlcad}. Pan et al.\ infer
feature instances and their precedence relations to recover feasible feature
histories~\citep{pan2026featurehistory}.

Language-model approaches to CAD include general-purpose vision-language
backbones such as Qwen2.5-VL~\citep{bai2025qwen} and methods tailored to CAD,
such as Seek-CAD~\citep{li2026seekcad}. GeoCAD targets local geometry
control~\citep{zhang2025geocad}, Text2CSG translates text into constructive solid
geometry programs~\citep{zhang2026text2csg}, Cadmium fine-tunes a code
model for text-driven design~\citep{govindarajan2026cadmium}, and Mind-CAD
generates an editable CAD program in a domain-specific language from an input
image~\citep{yuan2026mindcad}. Related work synthesises the corpus
itself, agentically at million scale without real
data~\citep{ataei2026zerotocad} or by grounding text to B-Rep
primitives~\citep{li2026programgen}. Reconstruction methods also use inputs
other than B-Reps: TransCAD infers sequences from point clouds~\citep{dupont2024transcad},
Img2CAD and GenCAD condition on a single image~\citep{chen2025img2cad,alam2025gencad},
and SelfSketch2CAD learns editable sequences from freehand
sketches~\citep{you2026selfsketch}. Popescu and Iacob generate CATIA macros
from human-validated interpretations of hand-drawn sketches~\citep{popescu2026sketchcad}. Rosnitschek et al.\ study
language-driven sizing and FreeCAD macro generation for bolted
connections~\citep{rosnitschek2026dialogue}.

For training and evaluation,
CADInstruct pairs parametric modelling sequences with natural-language
instructions~\citep{lv2025cadinstruct}. HPSketch provides parametric sketches
with advanced commands and geometric constraints~\citep{fan2025hpsketch}, and
EPICCAD pairs ordered feature histories and constraint data with B-Rep
exports~\citep{yin2026epiccad}.

Mainstream paradigms nevertheless depend on standard autoregressive transformers
trained with teacher forcing. Transplanted to CAD, where tens of causally linked
operations must be chained, this design invites an error cascade: a single
misselected pointer or topological error invalidates every later parameter
operation that depends on the affected entity, and as the chain extends the model
loses the initial macroscopic shape constraint
~\citep{qi2026pointercad,baumeister2026survey}. VeriReconFormer reforms SeqDecoder in
response. Fixed-length learnable positional queries replace the stepwise
predictive embedding, decoupling the fact of being at step $k$ from semantic
content, and the decoder retrieves geometric features through cross-attention
while receiving the global latent $\mathbf{z}$ directly, which cuts the path along
which local error amplifies across time steps. Because a parallel decoder no
longer reaches a natural stopping point, a dedicated head then predicts the
sequence length and fixes the end-of-sequence position.

\subsection{3D Representation Learning and Decorrelation Regularization}

Contrastive methods from 2D vision such as SimCLR and MoCo, together with B-Rep
pretraining work such as BRep-BERT, have demonstrated strong representation
learning efficacy~\citep{chen2020simclr,he2020moco,lou2023brepbert}. Recent studies
explore supervision tailored to CAD. State-CAD uses geometric accuracy and
topological consistency as rewards for reinforcement
fine-tuning~\citep{lin2026statecad}. Other approaches use visual feedback for
text-to-CAD~\citep{wang2025text2cad}, align visual and sequence
representations~\citep{tan2026img2cadseq}, or mask part of the
topological structure to obtain a self-supervised pretext
task~\citep{jiang2026maskedtopo}. These strengthen the signal of
individual samples, but applying conventional contrastive learning to the
decoupling of macro and micro features, that is, pushing the two representations
apart, would destroy the low-level topological continuity the two scales should
share, such as a common base curvature or face-adjacency pattern. The
Margin-Relaxed Decorrelation Loss used in this work relaxes strict decorrelation
with a tolerance boundary instead, suppressing high-dimensional semantic
entanglement while preserving the topological features shared by the two streams.

Read together, these three lines are complementary. Work on B-Rep representation
has made the topological graph tractable to neural networks, sequence generation
has established the operation sequence as a learnable target, and representation
learning has supplied the regularisers that keep a shared encoder from collapsing.
The same reading also makes the remaining gap visible. Each line handles the
topological structure, the separation of scales or the length of the sequence
implicitly, as a by-product of a model optimised for something else, so none of
them reports how much of its result depends on that property. The method presented
in Section~\ref{sec:method} gives each of the three its own mechanism, so that the
contribution of each can be measured on its own.

\begin{figure*}[htbp]
\centering
\includegraphics[width=\textwidth]{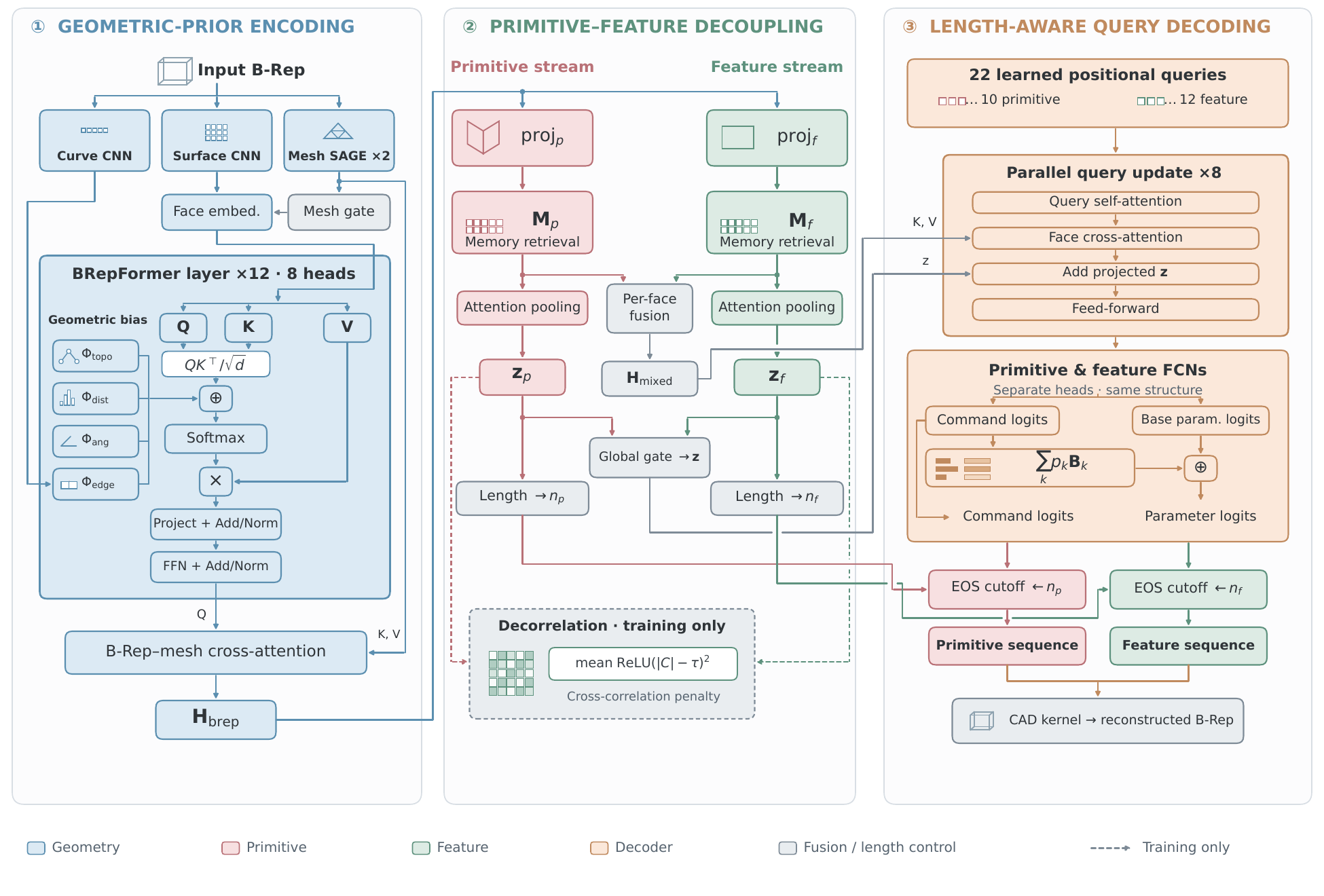}
\caption{Overall architecture of VeriReconFormer, in three stages.
(1) Geometric-prior encoding combines face and mesh features and adds four
geometric biases to the attention scores. The encoded faces then query the mesh
features. (2) Primitive--feature decoupling uses asymmetric projections and
separate memory banks. Per-face fusion produces $\mathbf{H}_{\mathrm{mixed}}$,
while attention pooling and global fusion produce $\mathbf{z}$. Dashed lines
indicate the training-only decorrelation penalty. (3) The parallel decoder
uses both representations. Each output head weights its parameter biases by
command probabilities, and separate length heads determine the end-of-sequence
cutoffs. A CAD kernel executes the resulting sequences to reconstruct the solid.}
\label{fig:arch}
\end{figure*}

\section{Method}\label{sec:method}

Parametric CAD reverse reconstruction is formalised as follows. Given a B-Rep
solid $\mathcal{B} = (\mathcal{F}, \mathcal{E}, \mathcal{I})$ with face set
$\mathcal{F} = \{f_1, \ldots, f_{N_f}\}$, edge set
$\mathcal{E} = \{e_1, \ldots, e_{N_e}\}$ and face--edge incidence matrix
$\mathcal{I} \in \{0,1\}^{N_e \times N_f}$, the model outputs a modelling
sequence $\mathcal{S} = \{(\hat{c}_1, \hat{\mathbf{a}}_1), \ldots,
(\hat{c}_N, \hat{\mathbf{a}}_N)\}$ in which $\hat{c}_i$ is a discrete operation
type and $\hat{\mathbf{a}}_i$ a continuous parameter vector. The sequence
follows the layered convention of CAD modelling and is divided by a separator
token into a primitive stage, which builds the main body from primitives by
boolean union, and a feature stage, which applies local detail to that body by
boolean subtraction, chamfering and filleting.

A B-Rep carries three kinds of information at once, a discrete topology, a
continuous surface and a heterogeneous operation set, and VeriReconFormer gives each
a distinct treatment. BRepFormer fuses topology and geometry inside a single
attention operator, Section~\ref{sec:encoder}. The dual-stream channel separates
the two scales at the encoder output, Section~\ref{sec:dimm}. SeqDecoder decodes
every position in parallel, Section~\ref{sec:decoder}.

Figure~\ref{fig:arch} places each mechanism where its property fails. The left
panel takes the first. Two faces are related twice over, once by the edges they
share and once by where they sit in space, and an encoder that keeps only one of
the two can rank them by connection or by proximity but never by both. BRepFormer
feeds both into the same attention score: a face and edge CNN encodes the
surface, a mesh encoder supplies a modality the topological graph does not
constrain, and four biases built from topological distance, Euclidean distance,
normal-vector angle and edge convexity are recomputed and added at every layer. A
face pair is then weighted by how it is connected and by where it lies at the
same time. The mesh enters twice, through a gate at the embedding layer and
through cross-attention at the exit, so it corrects face positions without
displacing the biases that decide relevance.

The middle panel takes the second. One part-level vector has to describe both the
contour that fixes the gross shape and the feature a machining operation removes,
and a representation trained end to end spends its capacity on whichever carries
the larger geometric magnitude. The encoder output is therefore projected
asymmetrically into two streams, one expanded and then compressed to condense
global semantics and one kept wide to retain local detail, each retrieving from
its own memory bank, and a global gate and a per-face gate recombine them at
their own scales. The margin-relaxed decorrelation loss holds the two apart
during training, which makes the separation a property of the objective rather
than an accident of the data.

The right panel takes the third. An autoregressive decoder settles the length by
when it happens to stop, and one wrong operation early in the chain propagates
through every step that follows. SeqDecoder removes the chain itself: learnable
positional queries occupy all positions at once, the global vector is added to
each of them, the decoupled face sequence serves as cross-attention memory, and a
soft-gated bias selects the parameter space of a step from the command predicted
for it. A dedicated length head then supplies the termination position as a
predicted quantity, which neither an autoregressive nor a parallel decoder
estimates.

Table~\ref{tab:symbols} collects the notation used throughout.

\begin{table*}[htbp]
\centering
\caption{List of symbols.}
\label{tab:symbols}
\footnotesize
\begin{tabular}{@{}llll@{}}
\toprule
\textbf{Symbol} & \textbf{Meaning} & \textbf{Symbol} & \textbf{Meaning} \\
\midrule
$\mathcal{B} = (\mathcal{F}, \mathcal{E}, \mathcal{I})$ & B-Rep solid: faces, edges, incidence & $\mathbf{H}_s, \mathbf{H}_c$ & Continuous face and edge features \\
$N_f, N_e$ & Number of faces and edges & $\mathbf{H}_{\text{mesh}}$ & Mesh-spatial face features \\
$D = 256$ & BRepFormer hidden dimension & $\mathbf{H}_{\text{brep}}$ & Encoder output face sequence \\
$H = 8$ & Attention heads per layer & $\mathbf{H}_{\text{mixed}}$ & Face sequence after per-face gating \\
$d_{\text{model}} = 512$ & Decoder hidden dimension & $\mathbf{z}_p, \mathbf{z}_f \in \mathbb{R}^{D}$ & Primitive and feature global latents \\
$d_z = 256$ & Global latent dimension & $\mathbf{z} \in \mathbb{R}^{D}$ & Global gated summary vector \\
$\Phi_{\text{spatial}}, \Phi_{\text{distance}}, \Phi_{\text{angle}}, \Phi_{\text{edge}}$ & Four attention bias matrices & $\mathbf{M}_p, \mathbf{M}_f$ & Primitive and feature memory banks \\
$K = 4096$ & Memory bank capacity & $m = 0.99$ & MoCo momentum coefficient \\
$\tau = 0.05$ & MRDL tolerance boundary & $\mathbf{m}(c_t) \in \{0,1\}^{N_{\text{args}}}$ & Parameter validity mask of type $c_t$ \\
$S = 22$ & Maximum sequence length, $10 + 12$ & $\mathcal{V}$ & Set of non-padding positions \\
$N_{\text{prim}} = 5$ & Number of primitive types & $\hat{c}_i, \hat{\mathbf{a}}_i$ & Predicted command and parameters at step $i$ \\
$N_{\text{feat}} = 24$ & Number of feature types & $\eta = 200$ & CD normalisation factor, $2 \times \text{scale}$ \\
$\lambda_{\text{args}} = 2.0$, $\lambda_{\text{reg}} = 0.01$ & CE and regression weights & $\mathbb{1}[\cdot]$ & Indicator function \\
\bottomrule
\end{tabular}
\end{table*}

\subsection{Closed-Loop Verified Dataset Construction}\label{sec:dataset}

Sequences are the scarce resource. B-Rep files record only the final geometry and
preserve no modelling history, so operation sequences cannot be extracted from
existing models. DeepCAD recovers only line, arc, circle and extrude from public
Onshape documents. ABC holds over a million B-Rep models without any sequence.
WHUCAD adds revolve, shell and mirror but synthesises most of its samples from
DeepCAD, so its sequences do not record real design history. MFCAD++ labels 25
machining features at face level with no
sequence~\citep{wu2021deepcad,koch2019abc,fan2025whucad,colligan2022hierarchical}.
The available repertoires are therefore too restricted to cover industrial
machining features, and the link between a sequence and its geometry is not
causally determined. Table~\ref{tab:dataset} compares the datasets.

A synthetic dataset was therefore built under two constraints. Every operation
must leave a geometric result observable in the B-Rep, which ties the sequence to
the solid causally. The discretised tokens must also rebuild a B-Rep consistent
with the original geometry, since otherwise the model learns a spurious mapping
from sequence to distorted geometry. Construction proceeds in three stages,
sequence generation, parameter discretisation and closed-loop verification.

\subsubsection{Hierarchical Sequence Generation with Dynamic Feature Balancing}

Generation starts from randomly sampled parametric operation sequences and
follows the two-stage logic of CAD modelling, body first and detail second. A
dynamic weighting mechanism balances the long-tailed feature distribution.

The primitive stage draws a seed primitive from box, prism, cylinder, cone and
sphere by area-weighted sampling. Box and prism dominate the seed choice with
probabilities of 65\% and 25\%, which supplies a regular geometric base for the
orthogonally aligned feature operations that follow. Between 0 and 7 further
primitives attach to faces selected by area weight and merge by boolean union,
and an attachment is admitted only if its intersection with the current solid
occupies 0.1\%--15\% of the new primitive volume. Size parameters are sampled
uniformly in the quantisation domain $[80, 180]$, and the spatial pose is drawn
from a random translation vector and a random quaternion. Primitives are ordered
by breadth-first traversal.

The feature stage covers 24 detail features and follows the conventions of
Brep2Seq~\citep{zhang2024brep2seq}. Cutting features such as through slots,
passages and holes are produced by subtracting a tool body from the solid. Edge
modifications apply a bevel or a tangent arc to an existing edge, with the radius
bounded to 5\%--15\% of the shortest adjacent edge. Auxiliary features use
dedicated tool-body logic involving solids of revolution or multi-section sweeps.
Between 1 and 10 features are applied by the dynamic sampler, at most two more
than the primitive count. Each subtraction requires a common volume of at least
95\% of the tool volume, or 70\% for blind holes. Duplicates within a Manhattan
distance of 1 are removed.

Under random sampling the 24 features follow a long-tailed distribution, with
through holes and rectangular through slots outnumbering O-rings and hexagonal
pockets by tens of times, which invites representational collapse. A global
statistics driven weighting scheme tracks feature frequency across batches,
raising types below a 3.5\% share by a factor of ten and suppressing those above
5.0\% by 0.1. The resulting shares fall in 0.8\%--5.0\% against an ideal uniform
share of $1/24 \approx 4.17\%$, which preserves the natural skew without drowning
the rarest types.

Each accepted pair is exported as quantised JSON and continuous STEP,
reconstructed through the Brep2Seq reconstructor and compared with the original.
The loop repeats until $\text{IoU} \geq 0.99$ and
$\text{CD}_{\text{norm}} \leq 5 \times 10^{-4}$.

Tables~\ref{tab:primitives} and~\ref{tab:features} give visual dictionaries of the
five primitive and 24 feature operations. Families divide by geometric
interaction. Family A holds through features whose tool bodies cross both sides
of the part, family B holds blind features that cut in from one side without
crossing, family C holds step features that cut a stepped recess into a local
region of a face, and family D holds edge modifications that generate a chamfer
or fillet directly on an edge.

\begin{table*}[htbp]
\centering
\caption{Visual dictionary of primitive operations.}
\label{tab:primitives}
\begin{tabular}{cccccc}
\toprule
Primitive & box & prism & cylinder & cone & sphere \\
\midrule
Geometry and parameters &
\includegraphics[width=0.11\textwidth]{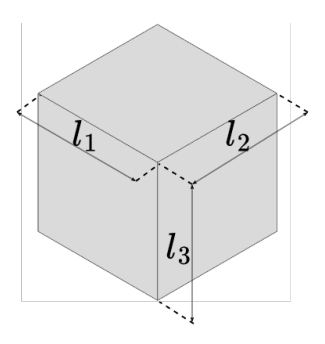} &
\includegraphics[width=0.11\textwidth]{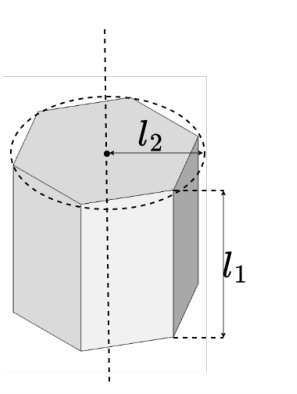} &
\includegraphics[width=0.11\textwidth]{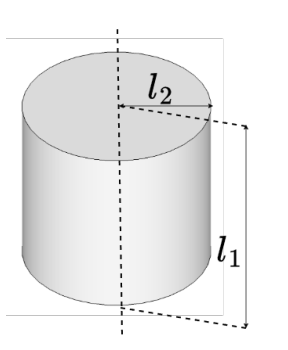} &
\includegraphics[width=0.11\textwidth]{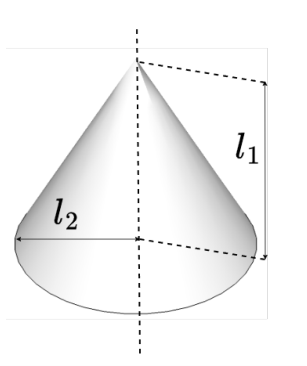} &
\includegraphics[width=0.11\textwidth]{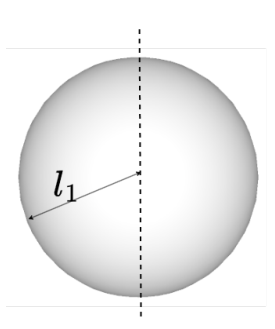} \\
\bottomrule
\end{tabular}
\end{table*}

\begin{table*}[htbp]
\centering
\caption{Visual dictionary of the 24 feature operations. Family labels: A through, B blind, C step, D edge modification.}
\label{tab:features}
\small
\setlength{\tabcolsep}{3pt}
\begin{tabular}{@{}*{6}{c}@{}}
\toprule
\includegraphics[width=0.145\textwidth]{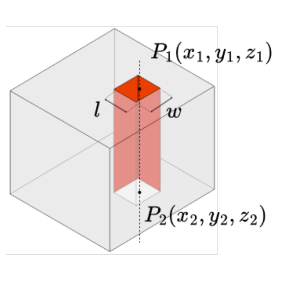} & \includegraphics[width=0.145\textwidth]{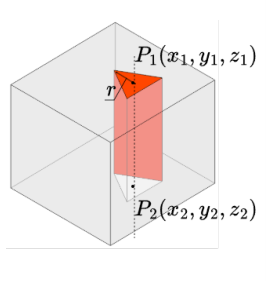} & \includegraphics[width=0.145\textwidth]{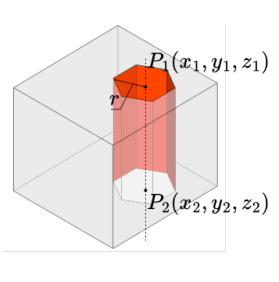} & \includegraphics[width=0.145\textwidth]{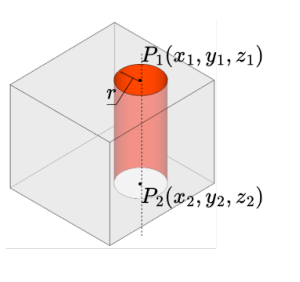} & \includegraphics[width=0.145\textwidth]{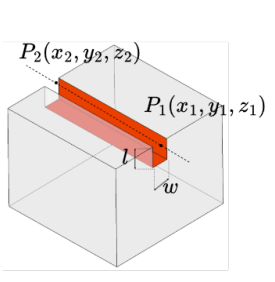} & \includegraphics[width=0.145\textwidth]{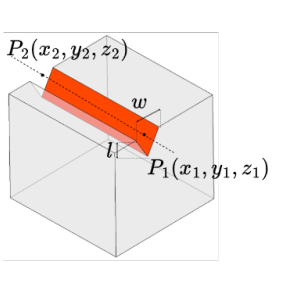} \\[-1pt]
\texttt{rect\_psg} & \texttt{tri\_psg} & \texttt{hexa\_psg} & \texttt{hole} & \texttt{rect\_slot} & \texttt{tri\_slot} \\[3pt]
\includegraphics[width=0.145\textwidth]{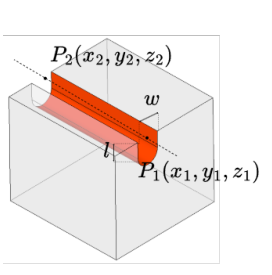} & \includegraphics[width=0.145\textwidth]{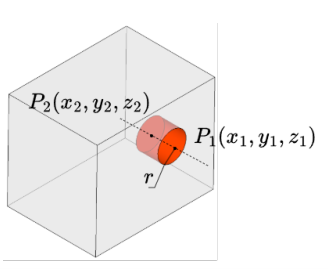} & \includegraphics[width=0.145\textwidth]{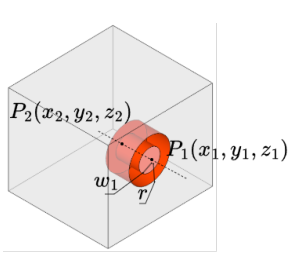} & \includegraphics[width=0.145\textwidth]{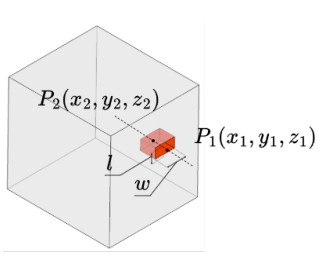} & \includegraphics[width=0.145\textwidth]{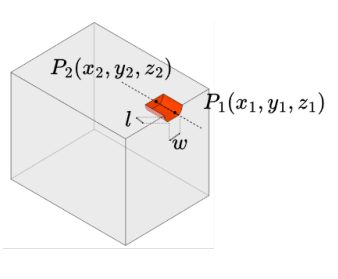} & \includegraphics[width=0.145\textwidth]{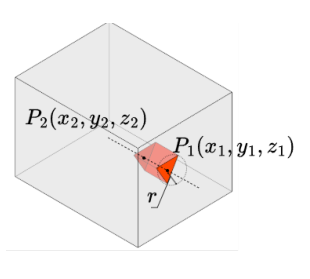} \\[-1pt]
\texttt{cir\_slot} & \texttt{b\_hole} & \texttt{o\_ring} & \texttt{rect\_pkt} & \texttt{key\_pkt} & \texttt{tri\_pkt} \\[3pt]
\includegraphics[width=0.145\textwidth]{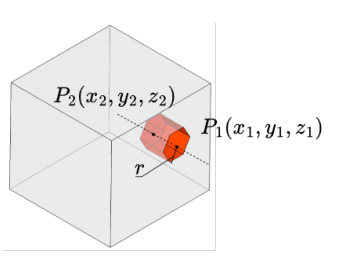} & \includegraphics[width=0.145\textwidth]{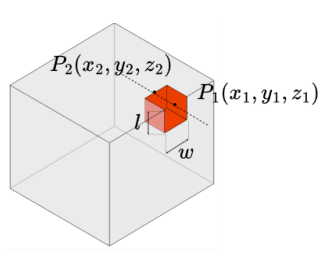} & \includegraphics[width=0.145\textwidth]{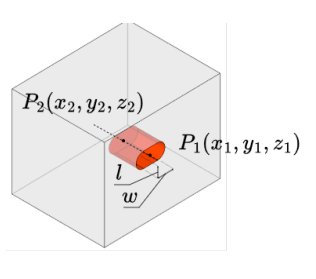} & \includegraphics[width=0.145\textwidth]{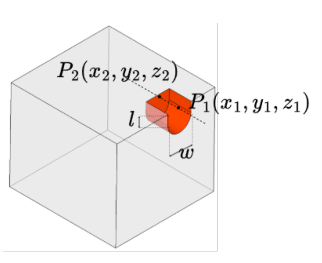} & \includegraphics[width=0.145\textwidth]{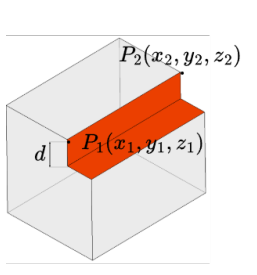} & \includegraphics[width=0.145\textwidth]{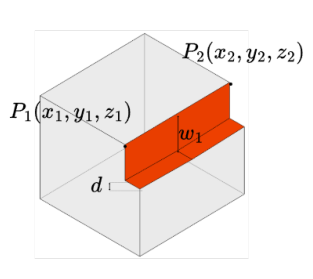} \\[-1pt]
\texttt{hexa\_pkt} & \texttt{rect\_b\_slot} & \texttt{cir\_b\_slot} & \texttt{u\_b\_slot} & \texttt{rect\_step} & \texttt{tside\_step} \\[3pt]
\includegraphics[width=0.145\textwidth]{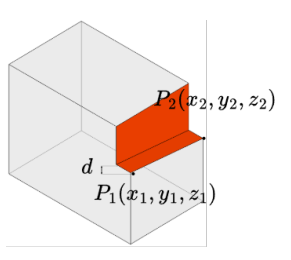} & \includegraphics[width=0.145\textwidth]{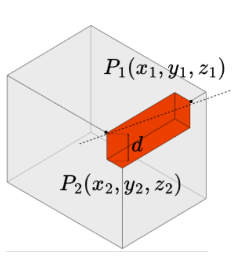} & \includegraphics[width=0.145\textwidth]{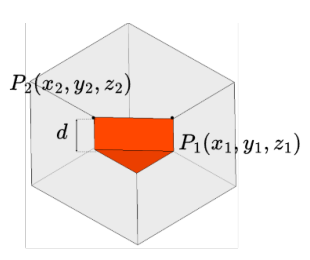} & \includegraphics[width=0.145\textwidth]{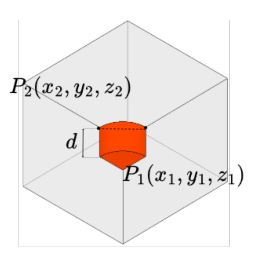} & \includegraphics[width=0.145\textwidth]{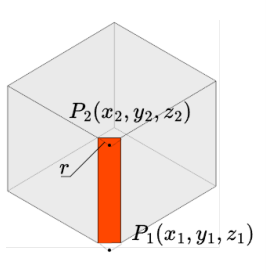} & \includegraphics[width=0.145\textwidth]{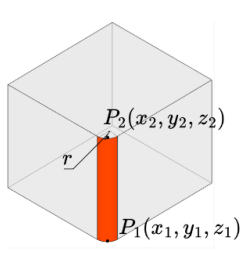} \\[-1pt]
\texttt{slant\_step} & \texttt{rect\_b\_step} & \texttt{tri\_step} & \texttt{cir\_step} & \texttt{chamfer} & \texttt{fillet} \\[3pt]
\bottomrule
\end{tabular}
\end{table*}

Tool-body construction obeys a geometric correctness constraint enforced by the
ext\_margin mechanism. A cutting tool must extend a margin beyond the face to be
removed so that the boolean subtraction produces a clean boundary. An
insufficient margin places the cut boundary on the part surface, producing
zero-thickness geometry or non-manifold edges that cause the CAD kernel to fail
or to return an invalid solid. The margin depends on feature type, being
$0.007 \times \text{scale}$ for through slots and passages and
$0.01 \times \text{scale}$ for blind slots and steps.

\subsubsection{Discretization of Continuous Parameters}

Parameters are discretised with the quantisation scheme of
Brep2Seq~\citep{zhang2024brep2seq}, which follows
DeepCAD~\citep{wu2021deepcad}. Each value maps to one of 256 bins at indices
1--256, with index 0 reserved for padding; coordinates are taken symmetrically
from $[-\text{scale}, \text{scale}]$, sizes from $[0, 2\times\text{scale}]$, and
quaternions from $[-1,1]$, renormalised at decoding. Each operation type uses
only a subset of the eleven slots, encoded by an explicit binary mask that acts
as the sparsity constraint of the loss, so masked dimensions receive no gradient.

\subsubsection{Closed-Loop Geometric Verification}

Discretisation introduces quantisation error, and a sequence that is valid in the
continuous domain may rebuild a B-Rep that differs from the original, most
visibly for small features. Every sample is therefore verified in a closed loop.
The tokens are decoded back to parameters, the operations are executed through the
OpenCASCADE kernel, and the reconstructed solid is compared with the original by
volumetric IoU,
$\text{IoU}_{\text{3D}} = |V_{\text{recon}} \cap V_{\text{orig}}| /
|V_{\text{recon}} \cup V_{\text{orig}}|$, and by normalised squared Chamfer
distance over point sets sampled on the two triangulated surfaces. A sample is
discarded when IoU falls below 0.99 or Chamfer distance rises above $0.0005$, which
keeps the correspondence between a sequence and its geometry causal instead of
contaminated by quantisation noise.

\begin{remark}
Closed-loop verification tests something a syntax check cannot. DeepCAD and its
successors validate a sequence by confirming that each command is legal and each
parameter within range, a test that is indifferent to whether the sequence rebuilds
the original solid; quantisation error alone can turn a legal sequence into a
distorted B-Rep. Executing the tokens through a kernel and comparing volumes makes
the correspondence between a sequence and its geometry a property of the data
rather than an assumption of the training objective.
\end{remark}

Verified B-Reps enter feature extraction. Each face yields a $10 \times 10$ UV
grid with face type and area, each edge a 10-point curve sample and a convexity
label, and the face set is triangulated for explicit spatial features. The
edge--face incidence matrix and convexity vector are precomputed to remove the
$O(N_f^2)$ loop from the collator, and all features are aligned by face index,
normalised by an adaptive bounding box and merged with the sequence tensor.

\begin{figure*}[htbp]
\centering
\includegraphics[width=0.86\textwidth]{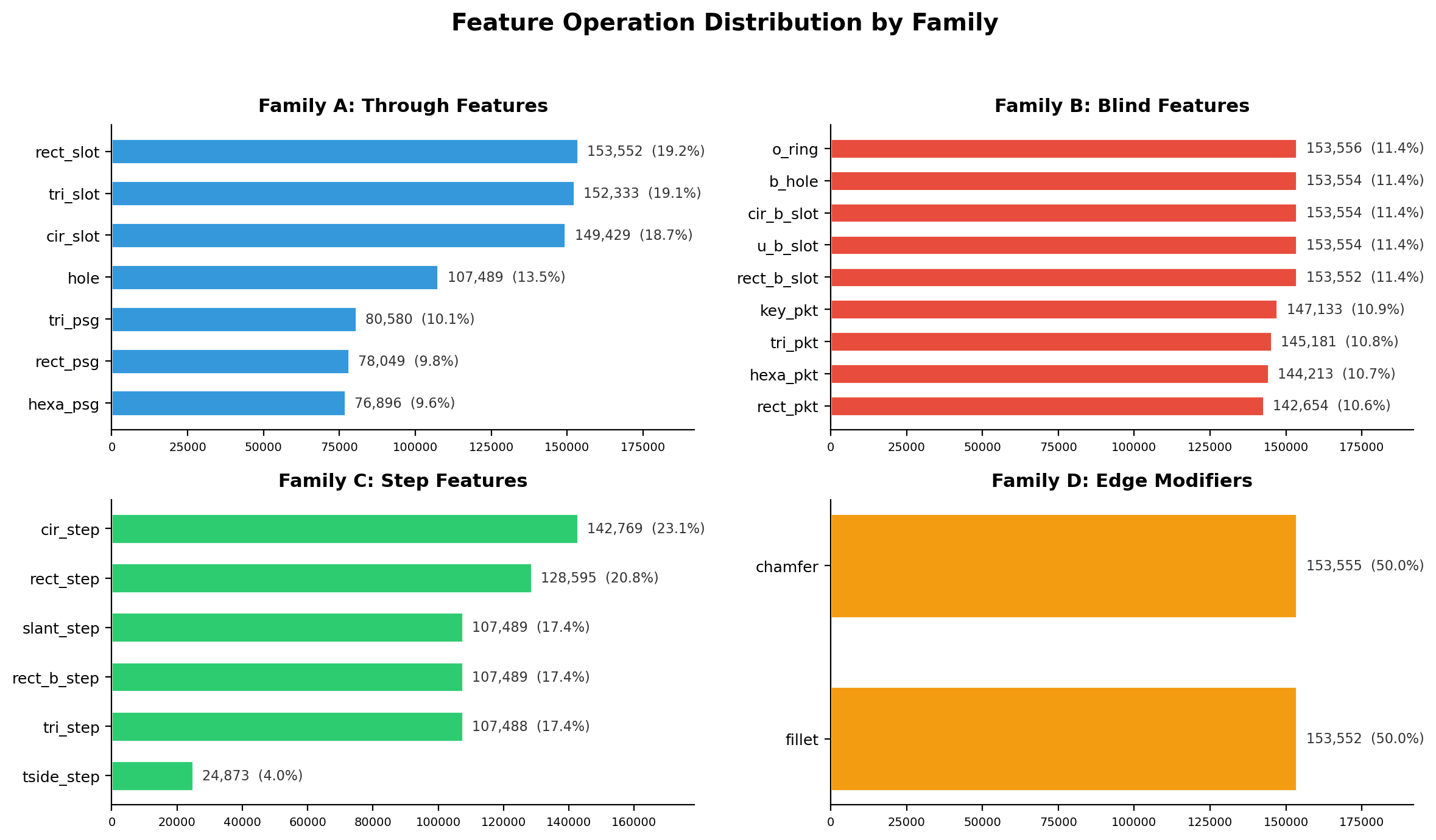}
\caption{Distribution of feature operation counts. Bars give the sample count of
each operation type within families A, B, C and D, annotated with the absolute
count and the share within its family.}
\label{fig:featdist}
\end{figure*}

The resulting dataset, VeriBRep, holds roughly one million verified B-Rep and
sequence pairs, split 8:1:1 into training, validation and test sets. It covers all five primitive
types and all 24 machining features. Family A contributes 7 types at about 26\%,
family B 9 types at about 44\%, family C 6 types at about 20\% and family D 2
types at about 10\%. Figure~\ref{fig:featdist} shows the per-type distribution.
Ablation
studies use a randomly drawn 300K subset, and the main experiment uses the
train split in full.

Table~\ref{tab:dataset} compares the dataset with existing CAD datasets. Beyond
metadata such as sample count and operation repertoire, geometric statistics
were computed under a single protocol to test whether a procedurally synthesised
dataset reaches the geometric complexity of real data. WHUCAD, MFCAD++ and
VeriBRep were measured by the same script over all samples. WHUCAD is counted by
the actual number of files in its B-Rep archive, against a nominal 146,066 in
its paper. ABC values come from its official statistics file, which covers
751,407 models or about 75\% of the whole. DeepCAD values were measured after
rebuilding B-Reps from its official reconstruction script over its official
split of 178,238 samples, of which 178,041 were rebuilt successfully, a coverage
of 99.89\%.

\begin{table*}[htbp]
\centering
\caption{Comparison with existing CAD datasets.}
\label{tab:dataset}
\begin{tabular}{lcccccccc}
\toprule
Dataset & Samples & Op.\ types & Sequence & B-Rep & Mean faces & Median faces & Edges & Vertices \\
\midrule
DeepCAD~\citep{wu2021deepcad} & 178,238 & 4 & \checkmark & $\times$ & 11.31 & 8 & 24.59 & 15.70 \\
WHUCAD~\citep{fan2025whucad} & 135,262 & -- & \checkmark & \checkmark & 11.29 & 8 & 24.73 & 15.97 \\
MFCAD++~\citep{colligan2022hierarchical} & 59,665 & 25 & $\times$ & \checkmark & 30.05 & 30 & 79.12 & 52.73 \\
ABC~\citep{koch2019abc} & 1,000,000 & -- & $\times$ & \checkmark & 61.96 & 23 & 161.29 & 104.63 \\
\textbf{Proposed} & 1,000,000 & 29 & \checkmark & \checkmark & 31.04 & 29 & 79.48 & 52.99 \\
\bottomrule
\end{tabular}
\end{table*}

Both the mean and the median face count are reported because all five
distributions are right-skewed, the mean reflecting overall scale and the median
the typical part. Their ratio measures dispersion directly and is 1.00 for
MFCAD++, 1.07 for VeriBRep, 1.41 for WHUCAD and DeepCAD, and 2.69 for
ABC. A ratio
near one indicates that the two statistics corroborate each other, whereas a ratio
well above one indicates that the mean is driven by a few large models and that
both must be read together; MFCAD++ at 30.05 against 31.04 for VeriBRep, and 30
against 29 in median, is direct evidence of a shared scale distribution. Edge and vertex
counts follow face count closely, so their shape is represented by it and no
separate median is listed.

Existing datasets leave a clear gap in machining-feature coverage. DeepCAD cannot
express the slots, pockets, holes and steps common in industrial parts. WHUCAD
uses a different feature taxonomy. MFCAD++ offers 25 comparable machining
features but only face-level labels with no sequence, which is precisely the
supervision a sequence task requires. ABC contains geometry and nothing else.
VeriBRep supplies explicit sequence annotations for primitives and 24 machining
features at million scale across 29 operation types, and every sample passes the
closed-loop check that retains only reconstructions reaching
$\text{IoU} \geq 0.99$ and $\text{CD}_{\text{norm}} \leq 5 \times 10^{-4}$.

The geometric scale of VeriBRep does not differ materially from that of MFCAD++, a
real industrial machining-feature dataset. The two datasets sit at 31.04 against
30.05 mean faces, 79.48 against 79.12 edges and 52.99 against 52.73 vertices, with
Cohen's $d$ of $-0.066$, $-0.009$ and $-0.009$ all close to zero. Among datasets
that also supply modelling sequences VeriBRep is the more complex. WHUCAD averages
11.29 faces against 31.04 for VeriBRep at $d = -1.34$, and even its hand-built
subset at 25.45 faces remains 22\% smaller at $d = 0.36$. DeepCAD averages 11.31
faces, and its concave-edge share of 12.03\%, a proxy for detail sculpting, is
under half the 30.97\% of VeriBRep. The mean of VeriBRep falls below that of the
general-purpose ABC dataset while the typical part does not, since ABC averages
61.96 faces but 20.09\% of its samples are multi-body assemblies, and its median of
23, or 18 over single-body samples, lies below the 29 of VeriBRep. The gap
reflects a strongly right-skewed ABC distribution, not a more complex typical part.

In summary, the dataset matches industrial machining-feature data in geometric
complexity and exceeds existing sequence datasets in scale and operation coverage.

\subsection{BRepFormer: Geometric-Prior Guided Cross-Modal Encoding}\label{sec:encoder}

A transformer encoder computes a weight between every pair of positions, but a
B-Rep is a sparse graph. Faces meet only through shared edges, a single face has
typically 3 to 8 topological neighbours, and the face count $N_f$ may reach
several hundred. Dense attention therefore mixes many geometrically unrelated
face pairs into the computation, with two consequences. The signal from important
neighbours is averaged away with that of irrelevant pairs. And the true
topological relations go unused, so the model must learn from scratch which
pairs deserve attention.

The design principle adopted here is that geometric structure should guide attention instead
of attention discovering structure on its own. BRepFormer follows it along three
paths, the first two of which together form the input encoding. The first is
parametric feature extraction, which encodes faces and edges
by CNN with topological semantic enhancement. The second is an explicit spatial
modality, which adds mesh-spatial features and dual-path cross-modal fusion. The
third is graph-guided attention, which injects four geometric biases into
self-attention.

\subsubsection{Input Encoding across the Parameter and Mesh Domains}

Neither extreme of receptive field serves on its own. Message passing confines
every exchange to a topological neighbour, so a face never perceives the rest of
the part, while dense attention lets every face perceive every other and dilutes
the topological relation that ought to have decided the exchange. The encoding
below keeps the global operator and supplies that relation as a prior.

A face in a B-Rep is a two-dimensional parametric surface and an edge a
one-dimensional parametric curve. BRepNet abstracts them into graph nodes and
relies on GNN message passing, whose local receptive field and over-smoothing
make long-range topology hard to capture~\citep{lambourne2021brepnet}. UV-Net
extracts UV-grid features but still aggregates by message passing, without
modelling surface class or edge convexity~\citep{jayaraman2021uvnet}. BRepFormer
instead applies to each entity a convolution matched to its intrinsic dimension.
A face is encoded from a regular $10\times10$ UV grid by a 2D CNN into a
256-dimensional feature, and an edge from 10 parameter samples by a 1D CNN. Each
face sample carries its coordinate, U and V tangents, their cross-product normal
and a trimming mask, and each edge sample its coordinate and normalised tangent.
Convolution over the parameter domain matches the manifold structure of the
entity, dense sampling preserves local detail, and translation invariance makes
the same surface type respond consistently under different parameterisations.

Explicit topological semantics sharpen face discrimination further. Face
in-degree, truncated at 63, marks hub faces that participate in many relations.
A face-type embedding injects surface class into the 2D CNN output through
$\text{Embedding}(7, D)$, and an edge-convexity embedding adds a convex, concave,
smooth or padding label through $\text{Embedding}(4, D)$. Convexity carries a
grouping signal. Two faces sharing a convex edge may belong to different
functional groups while being adjacent, two sharing a concave edge most likely
sit inside one feature, and two sharing a smooth edge may be treated as one
continuous surface. The raw face area, centroid and surface-type identifier,
together with in-degree, form a six-dimensional semantic vector that is projected
linearly and fused with the geometric feature. Face type tells the model what
surface this is, convexity what relation holds between two faces, and in-degree
how central the face is.

Face features describe the parametric surface and answer what shape a face has,
but not where in three-dimensional space it lies. Position and orientation are
implicit in the parameters of the surface equation, and a CNN recovers them poorly
from UV samples. A triangle mesh is therefore added as a complementary spatial
modality. Each face is triangulated into mesh nodes with coordinates and normals.
Every node carries a four-dimensional feature, is encoded into a 256-dimensional
representation by two DenseSAGEConv layers, and is pooled onto its face through
the node--face incidence matrix,
$\Hmesh[i] = |\mathcal{V}_i|^{-1} \sum_{v \in \mathcal{V}_i} \mathbf{h}_v$, where
$\mathcal{V}_i$ is the set of mesh nodes of face $i$. The output
$\mathbf{H}_{\text{mesh}} \in \mathbb{R}^{N_f \times D}$ gives every face an
explicit spatial representation carrying absolute coordinates.

Mesh-spatial and topological features must interact at several semantic levels,
and concatenation at the input establishes no deep alignment, so fusion proceeds
along two paths, early and late. Early fusion enters the face embedding through a
learnable gate,
\begin{equation}
\begin{gathered}
\mathbf{E}_{\text{face}} \leftarrow \mathbf{E}_{\text{face}} + {}  \sigma\left(\mathbf{W}_g \tilde{\Hmesh}\right) \odot \mathbf{W}_p \tilde{\Hmesh}, \\
 \tilde{\Hmesh} = \mathrm{LayerNorm}(\Hmesh)
\end{gathered},
\end{equation}
The gate replaces direct addition because surface types differ in their natural
dependence on spatial information. A planar face of constant normal already has
its position described by its topological connections, whereas a free-form
surface depends heavily on absolute position and orientation. Late fusion occurs
after the twelve self-attention layers, with the BRepFormer output as query and the
mesh features as key and value,
\begin{equation}
\begin{gathered}
\Hbrep \leftarrow \text{LayerNorm}\bigl(\Hbrep + {}\\
\qquad \text{Dropout}\bigl(\text{MHA}(\Hbrep, \Hmesh, \Hmesh)\bigr)\bigr).
\end{gathered}
\end{equation}
The completed topological reasoning thus retrieves the relevant spatial context
for each face, early fusion supplying position-aware topological encoding and late
fusion semantic-level alignment.

\subsubsection{Geometric-Prior Graph-Guided Self-Attention}

Four geometric signals enter the self-attention of every BRepFormer layer as
additive biases. For faces $m$ and $n$,
\begin{equation}
\begin{gathered}
A_{mn} = \frac{\mathbf{q}_m^\top \mathbf{k}_n}{\sqrt{d_k}} + \Phi_{\text{spatial}}(m, n) + \Phi_{\text{distance}}(m, n) \\
+ \Phi_{\text{angle}}(m, n) + \Phi_{\text{edge}}(m, n) .
\end{gathered}
\end{equation}
Each answers a different geometric question. The topological distance bias
$\Phi_{\text{spatial}}$ is built from a face adjacency matrix in which
$\mathbf{A}_{ij} = 1$ when faces $i$ and $j$ share an edge. Breadth-first search
gives the shortest-path hop count, truncated at $D_{\max} = 8$, and an embedding
lookup turns it into a per-head bias that grows more negative as two faces move
apart, which acts as a soft locality prior. The Euclidean distance bias
$\Phi_{\text{distance}}$ and the normal-vector angle bias $\Phi_{\text{angle}}$ compute,
over the valid sample pairs of each face pair, 64-bin histograms of Euclidean
distance and normal angle, projected into the head dimension. They supply a
geometric dimension that topological distance lacks, since two faces may share no
edge and still lie adjacent through a non-manifold contact introduced by boolean
union. The edge bias $\Phi_{\text{edge}}$ carries the most structural
information. Using the face--edge incidence matrix $\mathbf{I}$ and the edge
features $\mathbf{H}_c$, edge features are scattered into a face--face bias by an
Einstein summation,
\begin{equation}
\begin{split}
\Phi_{\text{edge}} &= \text{einsum}('en, eh, em \to hnm', \mathbf{I}, \mathbf{E}, \mathbf{I}), \\
\mathbf{E} &= \mathbf{W}_{\text{edge}} \mathbf{H}_c ,
\end{split}
\end{equation}
so that when two faces share an edge its convexity enters the bias directly, and
the term is zero otherwise. The four biases propagate through all twelve layers.
The output $\mathbf{H}_{\text{brep}} \in
\mathbb{R}^{N_f \times D}$ carries both topological semantics and precise spatial
coordinates, while primitive and feature information remain implicitly mixed, which
the dual-stream channel of Section~\ref{sec:dimm} makes explicit.

\begin{remark}
The four biases occupy a different position from the relative position encodings
familiar from graph transformers. A relative encoding is typically added once to
the input and then propagated by self-attention, whereas the four biases here are
recomputed and added to the attention scores at every one of the twelve layers, so
the same prior constrains the representation at each depth rather than only at
entry. Compared with message passing over the face-adjacency graph, which confines
each exchange to a topological neighbour, the bias form keeps attention dense and
makes distant face pairs expensive, so the receptive field widens without a
hop-count limit.
\end{remark}

\subsection{Dual-Stream Decoupling with Margin-Relaxed Decorrelation}\label{sec:dimm}

DeepCAD and SkexGen compress the whole modelling sequence into a single global
vector that the decoder expands item by item~\citep{wu2021deepcad,xu2022skexgen},
which erases the structural difference between primitives and features.
Primitives number only five operation types and define the macroscopic contour of
the part, with parameters dominated by global pose. Features number twenty-four
and sculpt local detail, with parameters dominated by local anchors and cutting
dimensions. Placing both in one projection space forces the model into a
compromise between two conflicting objectives: capacity spent resolving where the
body sits is capacity unavailable for resolving how deep a pocket cuts, and a
compromise struck inside one projection cannot be unwound later by the decoder.

A dual-stream channel is therefore placed at the encoder output. It adds no
encoder. The same $\mathbf{H}_{\text{brep}}$ is projected onto two paths, which
are merged after memory retrieval and gating into a single interface for the
decoder. Four stages compose the channel. The asymmetric projection head performs
the split, an external memory bank supplies historical reference, two levels of
gating merge the paths, and two regularisers hold the division during training.

The two paths share their input and differ in projection structure. The primitive
path expands to 512 dimensions and compresses back, with LayerNorm and GELU in
between, following the expand-then-compress pattern of
BYOL~\citep{grill2020byol}. Expansion raises rank capacity and prevents
dimensional collapse~\citep{li2022collapse}, compression condenses coarse
semantic content, and GELU introduces instability near the collapse equilibrium
so that the optimiser escapes the saddle point of representational
collapse~\citep{chaudhry2026projection}. The feature path keeps a wide-retention
form, two linear layers of unchanged width with LayerNorm and ReLU between them,
and so preserves dimensionality throughout,
\begin{equation}
\begin{gathered}
\mathbf{H}_p = \mathbf{W}_2^{p}\,\mathrm{GELU}\bigl(\mathrm{LN}(\mathbf{W}_1^{p}\Hbrep)\bigr), \\
\mathbf{H}_f = \mathbf{W}_2^{f}\,\mathrm{ReLU}\bigl(\mathrm{LN}(\mathbf{W}_1^{f}\Hbrep)\bigr),
\end{gathered}
\end{equation}
where $\mathbf{W}_1^{p} \in \mathbb{R}^{2D \times D}$ and $\mathbf{W}_2^{p} \in
\mathbb{R}^{D \times 2D}$ expand the primitive path to $2D = 512$ before
compressing it back, while $\mathbf{W}_1^{f}$ and $\mathbf{W}_2^{f} \in
\mathbb{R}^{D \times D}$ keep the feature path at full width. The capacity
difference gives gradients different return conditions along the two paths, and
the unconstrained wide path passes local geometric detail through intact.

The asymmetry is load-bearing rather than decorative. With one projector shared by
both paths the two would receive identical gradients and stay interchangeable up
to whatever the regularisers impose, so the decorrelation penalty would have to
separate a symmetry that the architecture never breaks. Expanding one path and
retaining the other breaks it structurally: the bottleneck discards variance along
the directions it compresses, so the two paths cannot collapse onto the same
subspace however the loss is weighted. Because the split is induced by architecture
rather than by supervision, no primitive or feature label is needed at training
time.

Each path also carries a 4096-slot external memory bank and retrieves from it by
cross-attention, with the projected face features as query,
\begin{equation}
\begin{gathered}
\Haug = \mathbf{W}_o\,\mathrm{softmax}\!\left(\frac{\mathbf{Q}\mathbf{K}_M^\top}{\sqrt{D}}\right)\mathbf{V}_M, \\
\mathbf{Q} = \mathbf{W}_q\mathbf{H}_p,\quad
\mathbf{K}_M = \mathbf{W}_k\mathbf{M}_p,\quad
\mathbf{V}_M = \mathbf{W}_v\mathbf{M}_p ,
\end{gathered}
\end{equation}
where $\mathbf{M}_p \in \mathbb{R}^{K \times D}$ is the primitive bank and the
same form applies to the feature path with $\mathbf{H}_f$ and $\mathbf{M}_f$. The
retrieved representation is not substituted for the input but added to it through
a per-face sigmoid gate, so the pathway can attenuate the retrieval where the
current face has no informative analog in the bank,
\begin{equation}
\mathbf{H}_p \leftarrow \mathrm{LN}\bigl(\mathbf{H}_p + \sigma(\mathbf{W}_g[\mathbf{H}_p;\Haug])\odot\Haug\bigr) .
\end{equation}
The bank is maintained by a momentum copy with
coefficient $m = 0.99$ in the manner of MoCo~\citep{he2020moco}, and is written by
attention-pooled global vectors rather than by raw face features, which keeps every
stored key in the statistical regime of the keys it will later be compared against.

Attention pooling learns a per-face weight through two linear layers with a
hyperbolic tangent between them, halving the dimension before reducing to a
scalar, and sums after softmax normalisation,
\begin{equation}
\begin{gathered}
\alpha_i = \mathrm{softmax}_i\bigl(\mathbf{w}^\top\tanh(\mathbf{W}_a\mathbf{h}_i^{p})\bigr), \\
\mathbf{z}_p = \sum_i \alpha_i\,\mathbf{h}_i^{p} ,
\end{gathered}
\end{equation}
with $\mathbf{W}_a \in \mathbb{R}^{(D/2)\times D}$, $\mathbf{w} \in
\mathbb{R}^{D/2}$ and $\mathbf{h}_i^{p}$ the $i$-th row of $\mathbf{H}_p$. The
same pooling runs on the feature path to give $\mathbf{z}_f$.

Fusion then happens at two levels, and the two answer different questions. The
global gate decides the macroscopic tendency of the whole sequence,
\begin{equation}
\mathbf{z} = \sigma(\mathbf{W}_{\text{global}}[\mathbf{z}_p, \mathbf{z}_f]) \odot \mathbf{z}_p + (1 - \sigma) \odot \mathbf{z}_f ,
\end{equation}
producing a single vector for the part. A part whose contour is fixed by a few
large primitives should draw mostly on the primitive stream, whereas a part shaped
by its machining features should draw mostly on the feature stream, and one scalar
weight expresses that preference.

The per-face gate answers a question the global gate cannot. Within a single part,
body planes and the faces bounding a local pocket want different sources: a
plane's position is already fixed by its topological neighbours, while the
sub-faces of a pocket carry the cutting dimensions. A two-layer MLP with LayerNorm
and ReLU between the layers produces a separate mixture for each face,
\begin{equation}
\begin{gathered}
\mathbf{g}_i = \sigma\bigl(\mathbf{W}_2^{g}\,\mathrm{ReLU}(\mathrm{LN}(\mathbf{W}_1^{g}[\mathbf{h}_i^{p};\mathbf{h}_i^{f}]))\bigr), \\
\mathbf{h}_i^{\text{mixed}} = \mathbf{g}_i \odot \mathbf{h}_i^{p} + (1-\mathbf{g}_i)\odot\mathbf{h}_i^{f} ,
\end{gathered}
\end{equation}
with $\mathbf{W}_1^{g} \in \mathbb{R}^{D \times 2D}$ and $\mathbf{W}_2^{g} \in
\mathbb{R}^{D \times D}$, so the two levels need not agree. The outputs
$\mathbf{z}$ and $\mathbf{H}_{\text{mixed}}$
form the dual input of SeqDecoder, and they enter it at different points:
$\mathbf{z}$ is added to every decoder position as a global prior, whereas
$\mathbf{H}_{\text{mixed}}$ serves as cross-attention memory.

Architecture alone does not guarantee that the two paths diverge, so two
constraints are added during training. One aligns the distribution of $\mathbf{z}_p$ across
batches. The other relaxes the decorrelation penalty with a tolerance boundary
$\tau = 0.05$, which protects the low-level topological features the two paths
share. Each global vector also carries a lightweight multi-label head supervised by
the presence of operation types, which gives the pooled vectors a direct gradient
from the only label available without annotation. Section~\ref{sec:loss} gives the
forms and weights of all three losses.

\begin{remark}
Strict decorrelation and the margin-relaxed form answer different questions.
Barlow Twins drives every off-diagonal entry of the cross-correlation matrix to
zero, which suits two augmented views of one sample that share no task-relevant
structure. Here the two streams describe the same solid at two scales, so a common
base curvature or face-adjacency pattern ought to survive in both. Penalising only
the correlations beyond the tolerance $\tau$ leaves that shared component free,
and the squared form makes the penalty grow quickly for the correlations that do
matter.
\end{remark}

\subsection{SeqDecoder: Length-Aware Query-Driven Decoding}\label{sec:decoder}

The decoder generates the whole operation sequence at once from the fused
representation produced by the dual-stream neck. Step $t$ of the sequence emits a
pair $(c_t, \mathbf{a}_t)$ in which $c_t \in \{0, \ldots, K-1\}$ is the operation
type index, with $K = 7$ in the primitive stage and $K = 26$ in the feature
stage, both including the start and end markers, and
$\mathbf{a}_t \in \{-1, 0, \ldots, 255\}^{N_{\text{args}}}$ is the corresponding
quantised parameter vector with $N_{\text{args}} = 11$, invalid dimensions being
marked as padding and excluded from the loss. Sparse validity is enforced by the
parameter validity mask of Section~\ref{sec:dataset}.

\begin{figure*}[htbp]
\centering
\includegraphics[width=0.60\textwidth]{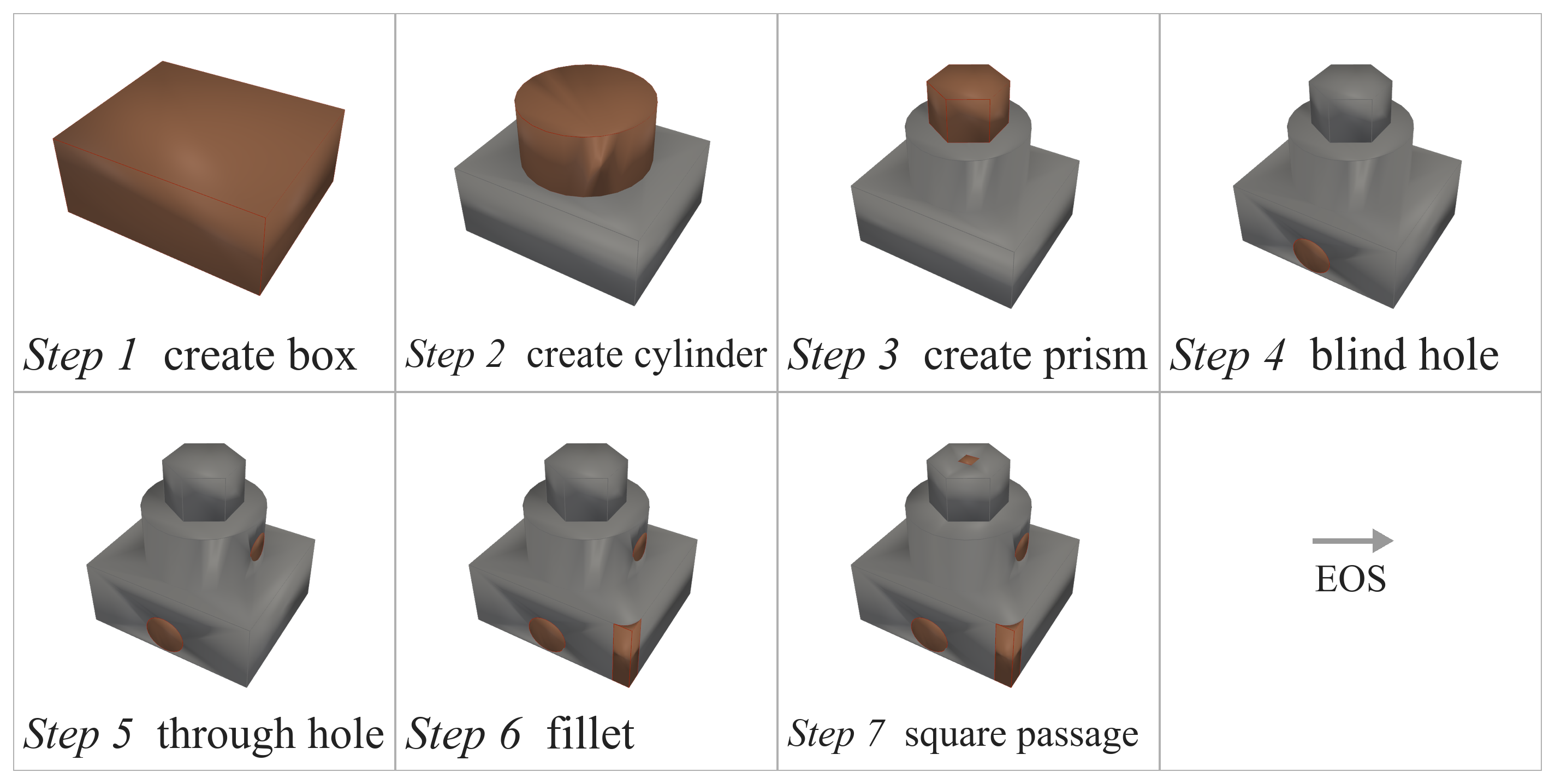}
\caption{Progressive reconstruction. A sequence of three primitive and four feature
steps is built from nothing. Each frame shows the model in grey for existing
geometry and orange for the region added or affected at that step, with the
operation name below.}
\label{fig:progressive}
\end{figure*}

Figure~\ref{fig:progressive} shows what such a sequence produces. Three primitive
and four feature steps build a part from a rectangular base through an added
cylinder, hexagonal prism, blind hole, through hole, fillet and square passage,
additive operations highlighting the geometry added at each step and subtractive
ones the faces or removed volumes produced.

The decoder faces two design challenges. Each decision must perceive a global
modelling intent, which answers which operation comes next, and a local geometric
detail, which answers on which face it acts and at what size. Parameter
prediction must also be conditioned on operation type, since a box is
parameterised by extents while a hole by position and radius, and one set of
weights shared across 29 types causes interference.

A standard autoregressive decoder feeds the prediction embedding of the previous
step into the next. Here a fixed-length set of learnable positional queries
$\mathbf{Q} \in \mathbb{R}^{S \times d_{\text{model}}}$ with $S = 22$ and
$d_{\text{model}} = 512$ forms the initial decoder input instead. The design
decouples sequence position from semantic content. The positional embedding
supplies awareness of being at step $k$ without depending on a possibly erroneous
prediction embedding from the previous step, which suppresses the error
accumulation common to autoregressive decoding.

Non-autoregressive parallel decoding appears in earlier sequence generation
work~\citep{zhang2024brep2seq}. The increments here are a length prediction head that
makes the termination position an explicit supervision target instead of an
implicit decoder judgement, and a soft-gated bias that conditions parameter
prediction on operation type.

Each decoder layer cascades three operations. Self-attention builds dependence
among the 22 sequence positions. Cross-attention lets the queries attend over all
face features $\mathbf{H}_{\text{mixed}}$, so the model learns which faces matter
at each step. The global vector $\mathbf{z}$ is projected and added to every
decoder position instead of serving as key and value, since $\mathbf{z}$
summarises the whole part and every position should perceive it equally. A
two-layer MLP with GELU then performs the non-linear transform.

Each layer uses pre-layer-norm, with LayerNorm preceding each sub-layer. Eight
layers are stacked with eight attention heads. After transformation the first
$S_{\text{primitive}}$ steps go to the primitive FCN head and the remaining
$S_{\text{feature}}$ steps to the feature FCN head.

Each FCN head contains a command classification branch and a parameter
prediction branch. Command classification is a standard linear classifier,
$\hat{\mathbf{c}} = \mathbf{W}_{\text{cmd}} \mathbf{h} \in \mathbb{R}^{K}$, with
$K = 7$ in the primitive stage and $K = 26$ in the feature stage. The parameter
branch must handle the parameter spaces of 29 heterogeneous operation types.

An independent parameter head per operation type costs
$O(K \cdot N_{\text{args}} \cdot D_{\text{args}})$ parameters, grows linearly with
the repertoire, and prevents the types from sharing statistics. Selecting the
head by ground-truth type amounts to hard gating, which diverts parameter
gradients into a wrong prediction space whenever early command classification is
unreliable. The scheme adopted here keeps shared weights and adds an independent bias term per
operation type, weighted softly by the predicted command probability,
\begin{equation}
\hat{\mathbf{a}} = \underbrace{\mathbf{W}_{\text{shared}} \mathbf{h}}_{\text{shared weights}} + \underbrace{\sum_{k=1}^{K} p_k \cdot \mathbf{B}_k}_{\text{soft-gated bias}}, \qquad p_k = \text{softmax}(\hat{\mathbf{c}})_k ,
\end{equation}
where $\mathbf{B}_k \in \mathbb{R}^{N_{\text{args}} \times D_{\text{args}}}$ is
the bias matrix dedicated to operation type $k$. The total parameter count is
$K \cdot N_{\text{args}} \cdot D_{\text{args}}$, a fraction $1/D$ of that of
independent heads. The formulation is differentiable throughout and needs no
schedule. Early in training the distribution of $p_k$ is diffuse and all biases
contribute to the gradient, and as command accuracy rises $p_k$ naturally
approaches one-hot without any threshold or stage switch.

SeqDecoder emits all 22 positions in parallel, and each predicts its operation
type and parameters independently. The model therefore holds no explicit length
signal, and the end-of-sequence symbol depends entirely on local decisions. On
short sequences it tends to predict that symbol late and regenerate the last
operation once, which produces over-generation; under-generation also occurs.
Such errors leave command-level and geometry-level metrics untouched, since
padding after the end symbol is excluded from accuracy and valid operations
determine the geometry, but they destroy position-by-position matching of the
whole sequence.

Length ambiguity is commonly resolved either by an independent predictor estimating
the target length from the input side~\citep{lee2018deterministic} or by a length
token whose position must output it~\citep{ghazvininejad2019maskpredict}. The
former is adopted here, attaching a linear classification head to each of the two global
latents $\mathbf{z}_p$ and $\mathbf{z}_f$ to predict the valid length of the two
segments,
\begin{equation}
\hat{n}_p = \arg\max \; \mathbf{W}_{\text{len}}^{p} \mathbf{z}_p, \qquad \hat{n}_f = \arg\max \; \mathbf{W}_{\text{len}}^{f} \mathbf{z}_f ,
\end{equation}
where $\mathbf{W}_{\text{len}}^{p} \in \mathbb{R}^{(S_{\text{primitive}}+1) \times D}$
and $\mathbf{W}_{\text{len}}^{f} \in \mathbb{R}^{(S_{\text{feature}}+1) \times D}$
cover lengths from zero to the maximum step count of the segment. Length
prediction and command prediction share one global representation but use
separate heads, which decouples how long the sequence is from what each step
does. At inference the predicted length truncates the command sequence, every
position beyond it being set to the end symbol while positions within it keep
the model prediction. The mechanism changes no content prediction and corrects
only the termination position.

\begin{remark}
Predicting the length from the input side differs from letting the decoder emit it.
A length token turns the termination position into one more position to classify,
so its accuracy is coupled to the content predictions that precede it, and an
autoregressive decoder instead inherits its stopping point from teacher-forcing
statistics, which is why over-generation concentrates on short sequences. Attaching
the head to the pooled global vector decouples the two, and the measurements
isolate the effect: over-generation falls from 24.10\% to 0.18\% on the 300K
subset and to 0.04\% at one million, while command accuracy and the geometric
metrics are unchanged.
\end{remark}

\subsection{Scale-Disentangling Training Objectives}\label{sec:loss}

The losses work at three levels, token-level reconstruction accuracy, structured
decoupling of the dual-stream representation, and semantic consistency. The
margin-relaxed decorrelation loss carries the decoupling level. The two streams
should capture information at different scales without becoming orthogonal, since
basic topological properties such as face curvature and edge adjacency ought to be
shared. A conventional cross-correlation penalty, such as the off-diagonal terms
of Barlow Twins, drives every dimension pair to zero and therefore penalises that
shared topology indiscriminately. The margin-relaxed loss instead penalises only
correlations whose magnitude exceeds a tolerance $\tau$, with a squared form so
that the penalty grows faster once the boundary is crossed. For feature matrices
$\mathbf{A}, \mathbf{B} \in \mathbb{R}^{B \times D}$ that are mean-centred and
L2-normalised along the batch, so that their inner product is the Pearson
correlation, the cross-correlation matrix $\mathbf{C} = \tilde{\mathbf{A}}^\top
\tilde{\mathbf{B}}$ gives
\begin{equation}
\mathcal{L}_{\text{MRDL}}(\mathbf{A}, \mathbf{B}) = \frac{1}{D^2} \sum_{i,j} \text{ReLU}\left(|\mathbf{C}_{ij}| - \tau\right)^2
\end{equation}
with $\tau = 0.05$. The loss is applied to three pairs: within the feature path
across two batch halves, which has no informational bottleneck and would otherwise
treat batch fluctuation as local detail, and between the two streams on each half,
which gives an unbiased estimate. Their sum is $\mathcal{L}_{\text{MRDL}}^{\text{total}}$.

A distribution alignment loss, $\mathcal{L}_{\text{sim}}$, stops the two streams
from diverging too far during decoupling. A domain adversarial network splits
$\mathbf{z}_p$ along the batch into two pseudo-domains and trains a three-layer
discriminator of hidden width 1024 through a gradient reversal layer, with
multi-kernel MMD as an alternative. The target is $\mathbf{z}_p$ rather than
$\mathbf{z}_f$ because the primitive path covers only five operation types, whose
low sample diversity makes within-batch sampling bias easy to mistake for signal.

Token-level supervision comes from a command classification loss and a parameter
prediction loss, computed per path. Command classification is cross entropy
restricted to $\mathcal{V}$, the intersection of the visibility and padding masks,
\begin{equation}
\mathcal{L}_{\text{cmd}} = -\frac{1}{|\mathcal{V}|} \sum_{i \in \mathcal{V}} \log \frac{\exp(\hat{\mathbf{c}}_{i, c_i})}{\sum_{k=1}^{K} \exp(\hat{\mathbf{c}}_{i, k})} .
\end{equation}
Parameters are predicted as a 257-class problem over the discretisation of
Section~\ref{sec:dataset}, the validity mask supplying the sparse target and
keeping invalid dimensions out of the gradient. This term is weighted by
$\lambda_{\text{args}} = 2.0$ because parameter optimisation is harder than
command classification.

Cross entropy cares only whether probability mass concentrates on the correct
bin, not how far the centre of the predicted distribution lies from the target. A
Soft-Argmax regression term closes this blind spot by adding the mean squared
error between the expectation of the softmax over normalised bin centres and the
normalised target,
\begin{equation}
\begin{gathered}
\mathcal{L}_{\text{reg}} = \text{MSE}\Biggl(\sum_{j=0}^{D_{\text{args}}-1} \frac{j}{D_{\text{args}}-1} \cdot \text{softmax}(\hat{\mathbf{a}})_j, \\
\frac{\text{clamp}(\mathbf{a}+1, 0, D_{\text{args}}-1)}{D_{\text{args}}-1}\Biggr),
\end{gathered}
\end{equation}
with weight $\lambda_{\text{reg}} = 0.01$ so that the regression term does not
dominate early training. Each path contributes $\mathcal{L}_{\text{recon}} =
\mathcal{L}_{\text{cmd}} + \lambda_{\text{args}} \mathcal{L}_{\text{args}} +
\lambda_{\text{reg}} \mathcal{L}_{\text{reg}}$, and the total reconstruction loss
is their sum, $\mathcal{L}_{\text{recon}}^{\text{total}} =
\mathcal{L}_{\text{recon}}^{\text{prim}} + \mathcal{L}_{\text{recon}}^{\text{feat}}$.

An auxiliary multi-label cross entropy over the two global vectors, supervised by
the operation types present in the ground truth, enters with weight $0.1$ as
$\mathcal{L}_{\text{aux}}$. The length head of Section~\ref{sec:decoder} is
supervised over the number of valid operations, excluding the start and end
symbols,
\begin{equation}
\mathcal{L}_{\text{len}} = \text{CE}(\hat{\mathbf{n}}_p, n_p) + \text{CE}(\hat{\mathbf{n}}_f, n_f),
\end{equation}
and is added to the reconstruction loss with equal weight and no extra
coefficient.

The total loss combines the five terms,
\begin{equation}
\mathcal{L} = \mathcal{L}_{\text{recon}}^{\text{total}} + 0.5 \cdot \mathcal{L}_{\text{sim}} + 0.5 \cdot \mathcal{L}_{\text{MRDL}}^{\text{total}} + \mathcal{L}_{\text{aux}} + \mathcal{L}_{\text{len}} .
\end{equation}

\section{Experiments}\label{sec:experiments}
\begin{figure*}[htbp]
\centering
\includegraphics[width=0.94\textwidth]{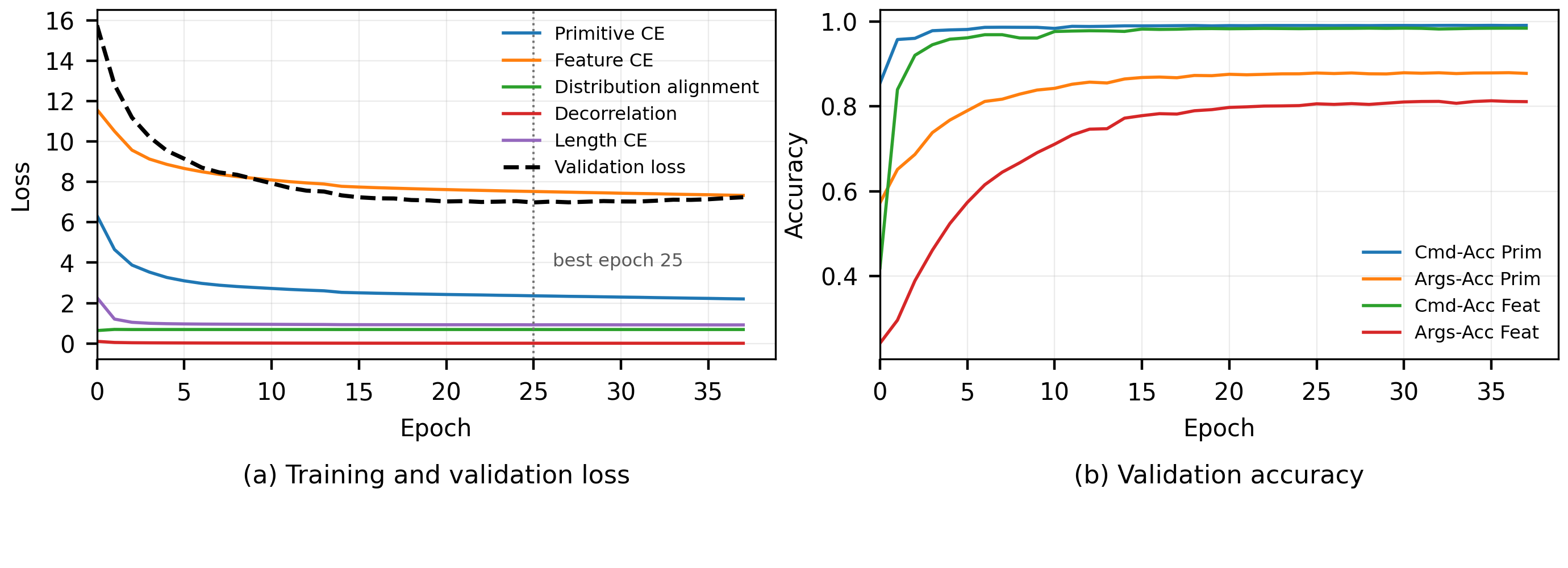}
\caption{Training on the million-scale set. (a) Individual loss terms and the
monitored validation loss. (b) The four validation accuracies. The dotted line
marks the epoch of lowest validation loss.}
\label{fig:traincurves}
\end{figure*}

\begin{figure*}[htbp]
\centering
\includegraphics[width=0.88\textwidth]{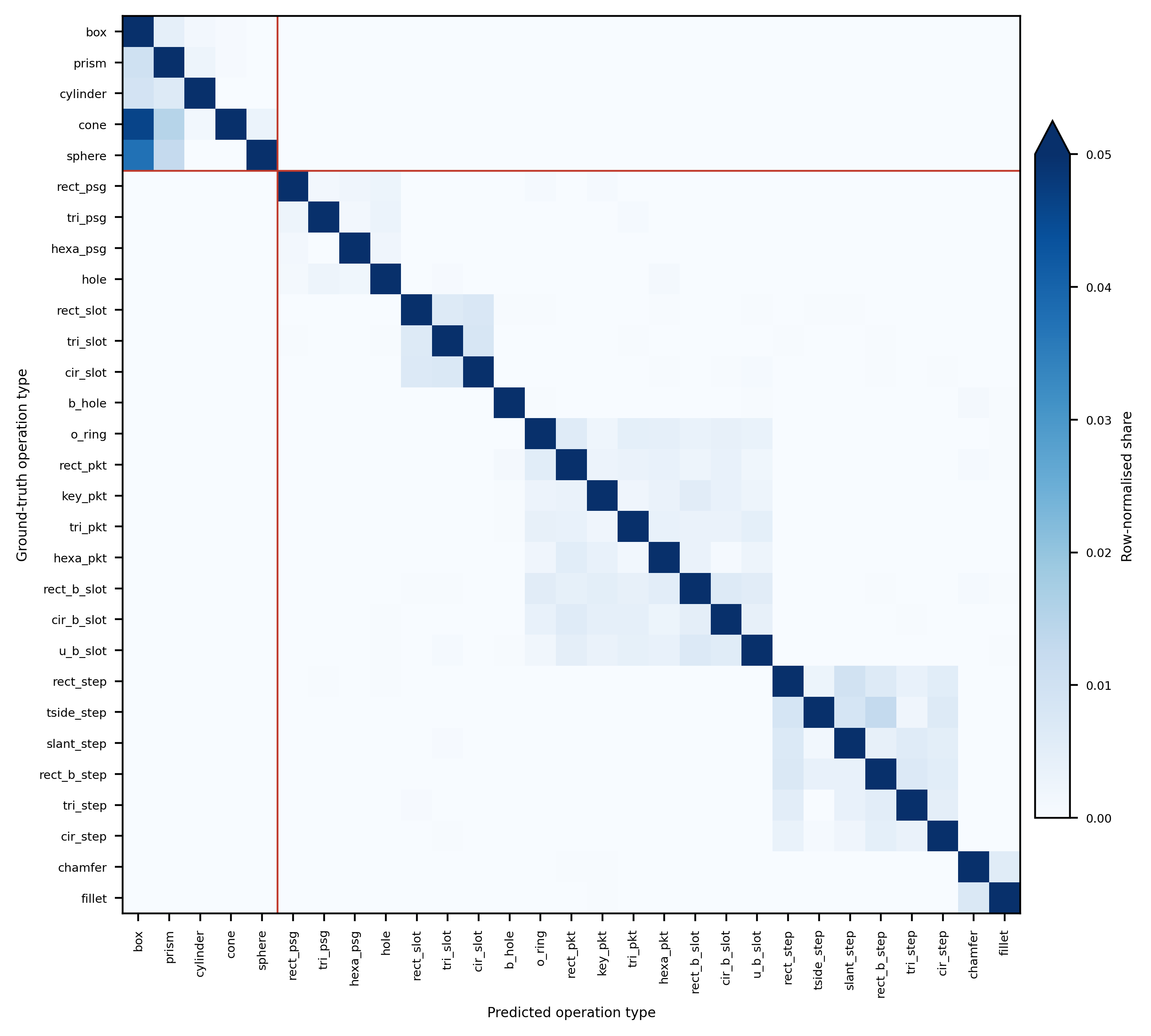}
\caption{Row-normalised confusion matrix over 29 operation types, from 20,000 test
samples and 129,871 aligned positions. Red lines separate the five primitive types
from the 24 machining features; the colour scale is clipped at 0.05 so that
off-diagonal errors stay visible.}
\label{fig:confusion}
\end{figure*}


This section first describes the data, the baselines, the model configuration, the
training procedure and the metrics, then compares VeriReconFormer with Brep2Seq and
UV-Net on the million-scale test set, isolate what each component contributes, test whether the
model transfers to two external datasets without fine-tuning, and close with a
qualitative comparison of the modelling sequences it produces against those of
Brep2Seq.

\subsection{Experimental Setup}

\textbf{Dataset.} Experiments use the closed-loop verified dataset of
Section~\ref{sec:dataset}. The main experiment draws on one million paired samples
split 8:1:1, and the ablation of Section~\ref{sec:ablation} uses a 300K subset under
the same ratio to control computational cost.

\textbf{Baselines.} Comparison is made against Brep2Seq~\citep{zhang2024brep2seq}
and UV-Net~\citep{jayaraman2021uvnet}, described in
Section~\ref{sec:related}. The UV-Net baseline here reuses the SeqDecoder, length head and losses of VeriReconFormer and
differs only in the B-Rep encoder, so the gap between the two isolates the
encoding scheme. All models share identical data splits, batch size, optimiser and
schedule and are tested under the same procedure, differing only in mixed
precision, VeriReconFormer and UV-Net using BF16 and Brep2Seq FP32.

\textbf{Model configuration.} BRepFormer uses hidden dimension $D = 256$ over 12
layers with 8 attention heads and a 1024-dimensional feed-forward layer at dropout
0.1, truncating face
in-degree at 63 and shortest-path distance at 8 with 64-bin distance and angle
histograms; the mesh encoder has two DenseSAGEConv layers. SeqDecoder uses
$d_{\text{model}} = 512$ over 8 layers and 8 heads at a maximum length of 22,
composed of 10 primitive and 12 feature steps. Memory banks have capacity
$K = 4096$ and momentum $m = 0.99$, and the projection and gating structures
follow Section~\ref{sec:dimm}.

\textbf{Implementation.} Models are implemented in PyTorch Lightning and trained on
two NVIDIA L20 GPUs of 46 GB each, the main experiment under two-GPU DDP and the
ablation variants one per GPU. Training uses AdamW with learning rate
$1 \times 10^{-4}$ and weight decay 0.01, linear warm-up over the first 5\% of
steps followed by cosine decay to
$1 \times 10^{-7}$, batch size 64, 4 workers at prefetch factor 4, gradient
clipping at 1.0 and an EMA coefficient of 0.99. The checkpoint with the lowest
validation loss is tested, with early stopping at patience 10.

\textbf{Metrics.} Reconstruction quality is evaluated at three levels, because a
predicted sequence can fail in three distinct ways that no single number captures:
an operation type may be wrong, the sequence may have the wrong length or order, and
a correct sequence may still place its parameters inaccurately.

At command level, command accuracy measures the correctness of the predicted
operation type at each step. With predicted commands $\hat{c}_1, \ldots,
\hat{c}_L$, ground truth $c_1, \ldots, c_L$ and
$\mathcal{V} = \{t \mid c_t \neq \text{EOS}\}$ excluding padding,
$\text{Cmd-Acc} = |\mathcal{V}|^{-1} \sum_{t \in \mathcal{V}} \mathbb{1}[\hat{c}_t = c_t]$.
Parameter accuracy measures parameter precision conditional on a correct command.
Each operation type $c_t$ carries its own validity mask $\mathbf{m}(c_t) \in
\{0,1\}^{N_{\text{args}}}$ with $N_{\text{args}} = 11$, and only valid dimensions
count, a prediction being correct when its bin deviates from the ground-truth bin
by less than five bins, about 2\% of the quantisation range,
\begin{equation}
\begin{gathered}
\text{Args-Acc} = \frac{\sum_{t \in \mathcal{V}} \mathbb{1}[\hat{c}_t = c_t] \sum_{k} m_k(c_t) \, \mathbb{1}[|\hat{a}_{t,k} - a_{t,k}| < 5]}{\sum_{t \in \mathcal{V}} \mathbb{1}[\hat{c}_t = c_t] \sum_{k} m_k(c_t)} .
\end{gathered}
\end{equation}

Exact command-sequence match compares the command types and order in both
segments. Parameter values are evaluated separately.
$\text{Seq-Match} = \mathbb{1}[\hat{\mathbf{c}}_{\text{prim}} = \mathbf{c}_{\text{prim}} \wedge \hat{\mathbf{c}}_{\text{feat}} = \mathbf{c}_{\text{feat}}]$.

At geometry level, exact volumetric IoU rebuilds the predicted sequence into a
B-Rep solid through the OpenCASCADE kernel and obtains the intersection volume by
a boolean intersection,
\begin{equation}
\text{IoU-3D} = \frac{V_{\text{inter}}}{V_{\text{pred}} + V_{\text{gt}} - V_{\text{inter}}} .
\end{equation}
Normalised squared Chamfer distance samples point sets from the triangulated
surfaces of the reconstructed and ground-truth solids, maps them into $[-1,1]$
through the normalisation factor $\eta = 2.0 \times \text{scale}$ with
$\text{scale} = 100.0$, and averages the bidirectional nearest-neighbour squared
distances,
\begin{equation}
\begin{gathered}
\text{CD} = {}  \frac{1}{|\Ppred|} \sum_{\mathbf{p} \in \Ppred} \min_{\mathbf{q} \in \Pgt} \left\| \frac{\mathbf{p}}{\eta} - \frac{\mathbf{q}}{\eta} \right\|^2 \\
 + \frac{1}{|\Pgt|} \sum_{\mathbf{q} \in \Pgt} \min_{\mathbf{p} \in \Ppred} \left\| \frac{\mathbf{q}}{\eta} - \frac{\mathbf{p}}{\eta} \right\|^2 .
\end{gathered}
\end{equation}

\textbf{Evaluation protocol.} The online metrics of command accuracy and parameter
accuracy are computed over all 100,000 test samples. The geometric metrics of IoU-3D, Chamfer distance and
sequence match are likewise computed offline over the complete test splits of 100,000 and 30,000 samples, respectively. Reported geometric
means use the samples for which the corresponding metric is defined.

\subsection{Main Results}\label{sec:main}

VeriReconFormer leads the two baselines on all seven metrics of the million-scale
test set, under the architectures and configurations of
Section~\ref{sec:experiments}. Table~\ref{tab:main} reports the numbers.

\begin{table*}[htbp]
\centering
\caption{Main results on the 1M test set. Bold marks the better result.}
\label{tab:main}
\begin{tabular}{lccccccc}
\toprule
Method & \makecell{Cmd-Acc\\Prim} $\uparrow$ & \makecell{Cmd-Acc\\Feat} $\uparrow$ & \makecell{Args-Acc\\Prim} $\uparrow$ & \makecell{Args-Acc\\Feat} $\uparrow$ & IoU-3D $\uparrow$ & CD $\downarrow$ & \makecell{Seq-\\Match} $\uparrow$ \\
\midrule
Brep2Seq & 0.9903 & 0.9701 & 0.8397 & 0.6952 & 0.7989 & 0.0098 & 0.8816 \\
UV-Net & 0.9772 & 0.9494 & 0.8223 & 0.7123 & 0.7817 & 0.0087 & 0.7834 \\
\textbf{VeriReconFormer} & \textbf{0.9907} & \textbf{0.9843} & \textbf{0.8790} & \textbf{0.8081} & \textbf{0.8158} & \textbf{0.0052} & \textbf{0.9361} \\
\bottomrule
\end{tabular}
\end{table*}

Against Brep2Seq
it raises feature command accuracy by 1.42 percentage points and primitive and
feature parameter accuracy by 3.93 and 11.29 points respectively, the
parameter-level gain far exceeding the command-level one, which indicates that
cross-modal encoding and geometric attention biases mainly improve prediction
over heterogeneous parameter spaces instead of merely sharpening operation-type
discrimination. At geometry level IoU-3D rises by 1.70 points, normalised Chamfer
distance falls by 47.3\%, and sequence match rises by 5.45 points.

The comparison between UV-Net and VeriReconFormer isolates the encoder, since the two
share the decoder, length head and losses. UV-Net trails by 1.35, 3.49, 5.67 and
9.58 points on the four per-position metrics, yet the gap in sequence match reaches
15.27 points, wider than any per-position gap. The amplification follows from how
sequence match is decided, since it requires every position of both segments to be
correct at once and a small per-position deficit accumulates along the sequence.
Sequence-level metrics are therefore the most sensitive to encoding quality. The
behaviour against Brep2Seq follows the same pattern, a 5.45-point lead in sequence
match against a 1.42-point lead in feature command accuracy.

Sequence match is the only metric sensitive to length error, since a
non-autoregressive decoder holds no explicit length signal and readily predicts the
end symbol late on short sequences. The length head turns sequence length into an
explicit target, so the termination position follows from the predicted length,
not from the decoder's inference. An error attribution diagnostic over 5,000
samples on the 300K subset, without the length head, puts over-generation at
24.10\%, and attaching the head at the same scale lowers it to 0.18\%, so the
reduction is measured within one scale before being confirmed at the larger one.
On one million the same diagnostic finds over-generation in 0.04\%, under-generation in 1.22\% and
ordering errors in 4.54\%, so the error structure is dominated by ordering while
command accuracy stays at 99.07\% and 98.43\%.

\begin{figure}[htbp]
\centering
\includegraphics[width=\columnwidth]{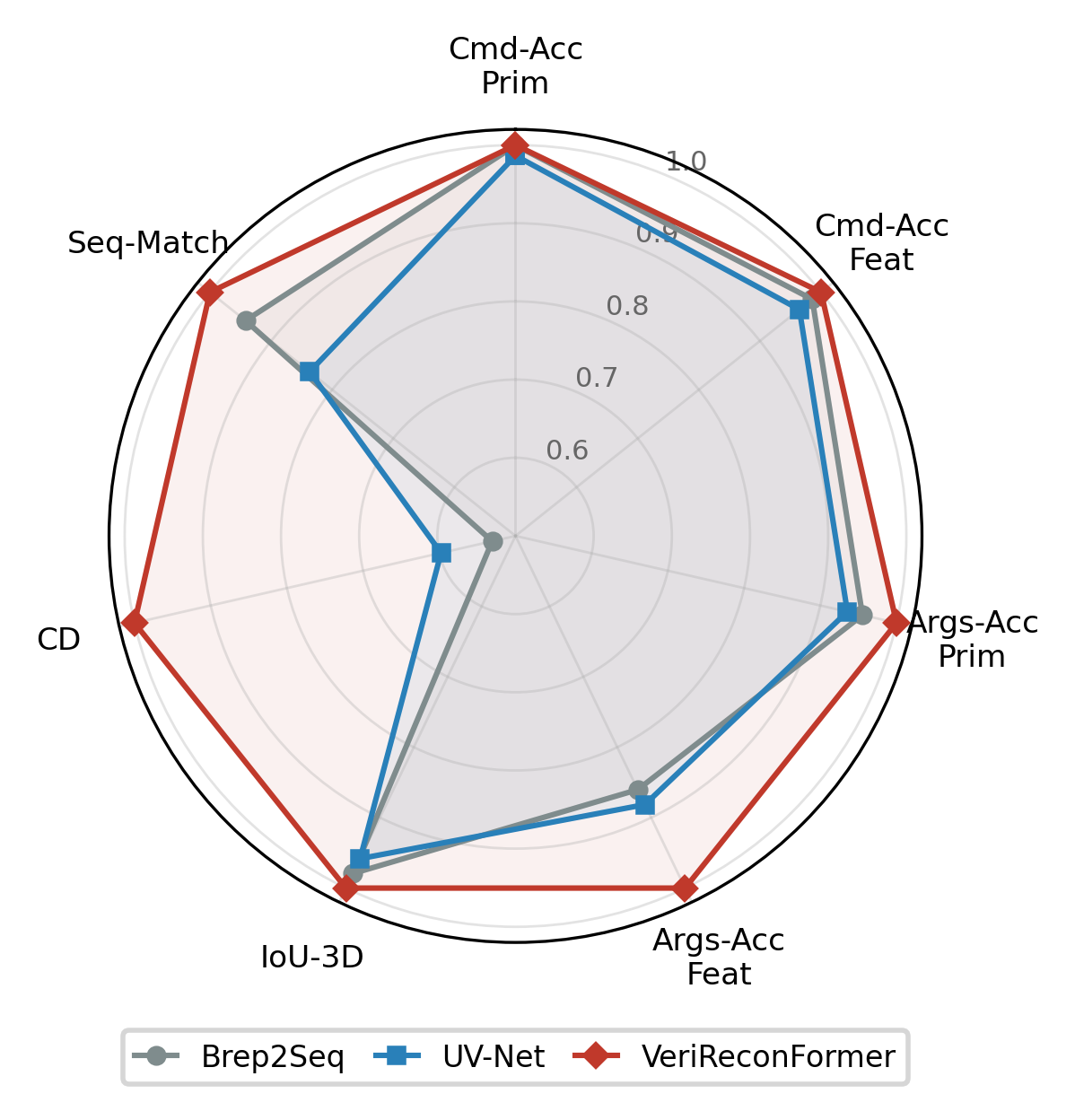}
\caption{The seven metrics of Table~\ref{tab:main} on a common radial scale. Each
axis is normalised to the best value among the three models, Chamfer distance being
inverted so that the outer ring always marks the better result.}
\label{fig:radar}
\end{figure}

Figure~\ref{fig:radar} places the seven metrics of the three models on one radial
scale. On primitive command accuracy the three are within 1.4 points of each other,
whereas on Chamfer distance the two baselines retain only 0.60 and 0.53 of the best
value, and on sequence match 0.94 and 0.84.

\subsection{Ablation of Geometric Priors and Mesh Complement}\label{sec:ablation}

The contribution of each encoder component is isolated here. The mesh modality and the
geometric biases switch independently, which gives a $2 \times 2$ factorial
design over four variants, a baseline, geometric biases only, mesh only, and
both. All variants train on the 300K subset under an 8:1:1 split with identical
configurations and hyper-parameters, and each is tested at the checkpoint with
the lowest validation loss.

Table~\ref{tab:ablation} gives the seven metrics of the four variants, the first
three columns recording how the mesh modality and the geometric biases are set in
each. The four accuracy figures come from the checkpoint with the best validation
loss in each variant, and the geometric metrics are computed offline over the
complete test set of the 300K subset, all four variants sharing the same 30,000
test samples.

\begin{table*}[htbp]
\centering
\caption{$2\times2$ factorial ablation over encoder components. Bold marks the best
value in each column; arrows mark whether larger or smaller is better.}
\label{tab:ablation}
\footnotesize
\begin{tabular}{lccccccccc}
\toprule
Variant & Mesh & Bias & \makecell{Cmd-Acc\\Prim} $\uparrow$ & \makecell{Cmd-Acc\\Feat} $\uparrow$ & \makecell{Args-Acc\\Prim} $\uparrow$ & \makecell{Args-Acc\\Feat} $\uparrow$ & \makecell{Seq-\\Match} $\uparrow$ & IoU-3D $\uparrow$ & CD $\downarrow$ \\
\midrule
Baseline       & $\times$     & $\times$     & 0.9844 & 0.9609 & 0.8242 & 0.6833 & 0.8720 & 0.7782 & 0.0080 \\
Geometric only & $\times$     & \checkmark   & \textbf{0.9891} & \textbf{0.9765} & \textbf{0.8434} & 0.7187 & \textbf{0.9151} & 0.7918 & 0.0066 \\
Mesh only      & \checkmark   & $\times$     & 0.9841 & 0.9685 & 0.8253 & 0.6907 & 0.8901 & 0.7809 & 0.0076 \\
Both           & \checkmark   & \checkmark   & 0.9874 & \textbf{0.9765} & 0.8427 & \textbf{0.7237} & 0.9125 & \textbf{0.7946} & \textbf{0.0062} \\
\bottomrule
\end{tabular}

\end{table*}

Table~\ref{tab:paired} reports per-sample paired tests between the four cells.
Each pair is aligned by identifier over all 30,000 test samples and differenced
sample by sample, with Cohen's $d_z$ in brackets.

\begin{table*}[htbp]
\centering
\caption{Pairwise paired tests over the 30,000 test samples of the ablation
subset. Each cell gives the mean per-sample difference of the first variant minus
the second, with Cohen's $d_z$ in brackets; for Seq-Match and IoU-3D a positive
value favours the first and for CD a negative one. $p<0.001$ unless marked n.s.,
the only such case being the Seq-Match entry of the third row at $p=0.071$.}
\label{tab:paired}
\begin{tabular}{lccc}
\toprule
Comparison & $\Delta$ Seq-Match & $\Delta$ IoU-3D & $\Delta$ CD \\
\midrule
Geometric only $-$ Baseline & +4.31 [0.145] & +1.36 [0.114] & $-$0.00133 [$-$0.105] \\
Mesh only $-$ Baseline & +1.82 [0.062] & +0.27 [0.023] & $-$0.00040 [$-$0.032] \\
Both $-$ Geometric only & $-$0.26 [$-$0.010] n.s. & +0.28 [0.025] & $-$0.00042 [$-$0.036] \\
Both $-$ Mesh only & +2.24 [0.079] & +1.37 [0.117] & $-$0.00135 [$-$0.110] \\
\bottomrule
\end{tabular}
\end{table*}

\begin{figure*}[!t]
\centering
\includegraphics[width=0.70\textwidth]{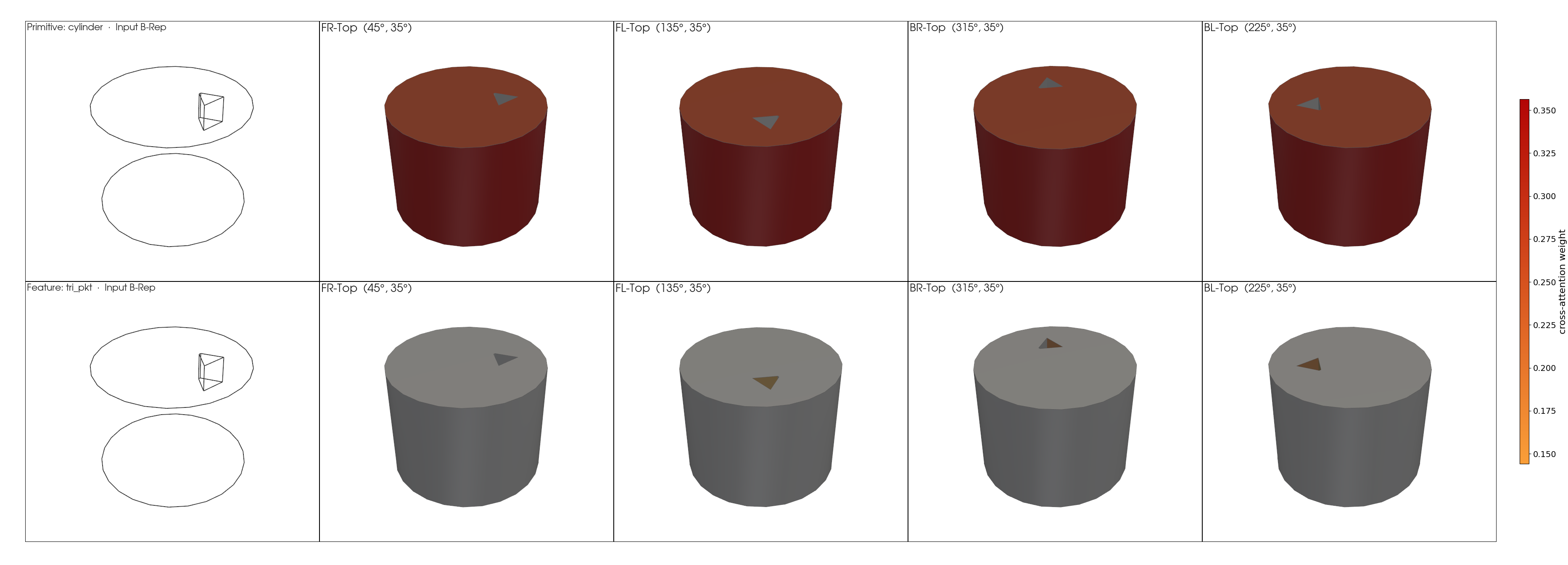}\par\vspace{2pt}
\includegraphics[width=0.70\textwidth]{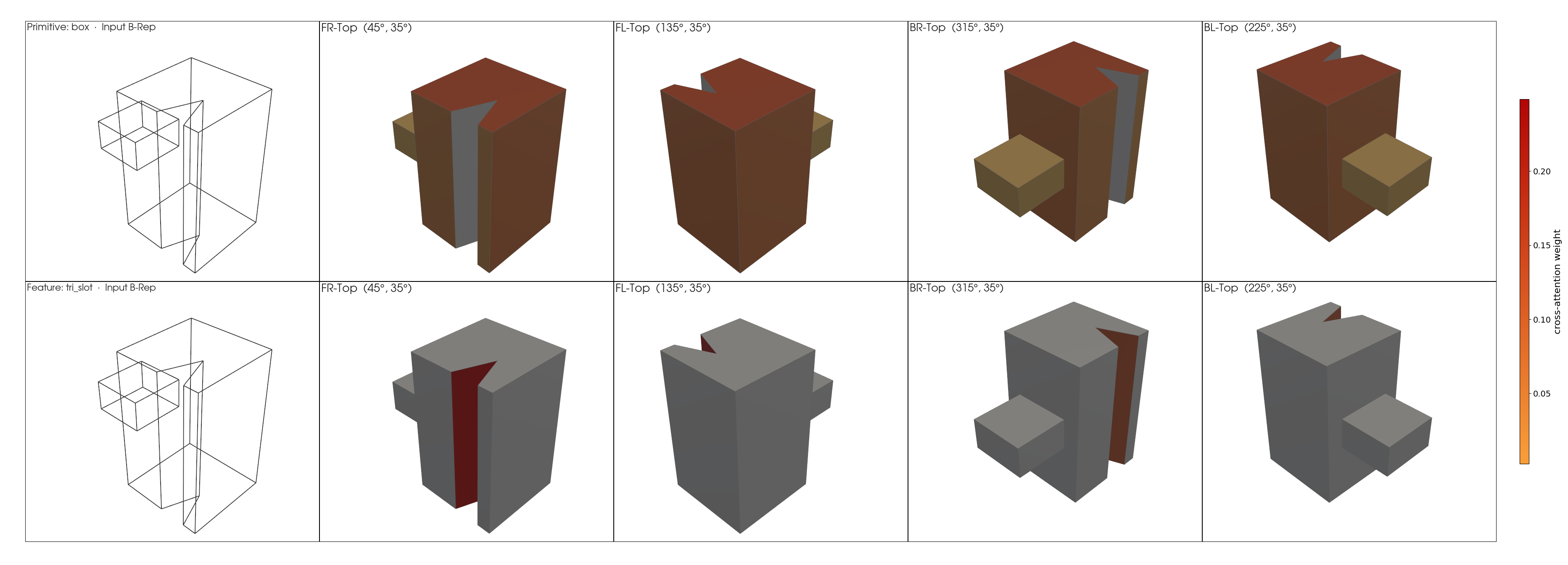}\par\vspace{2pt}
\includegraphics[width=0.70\textwidth]{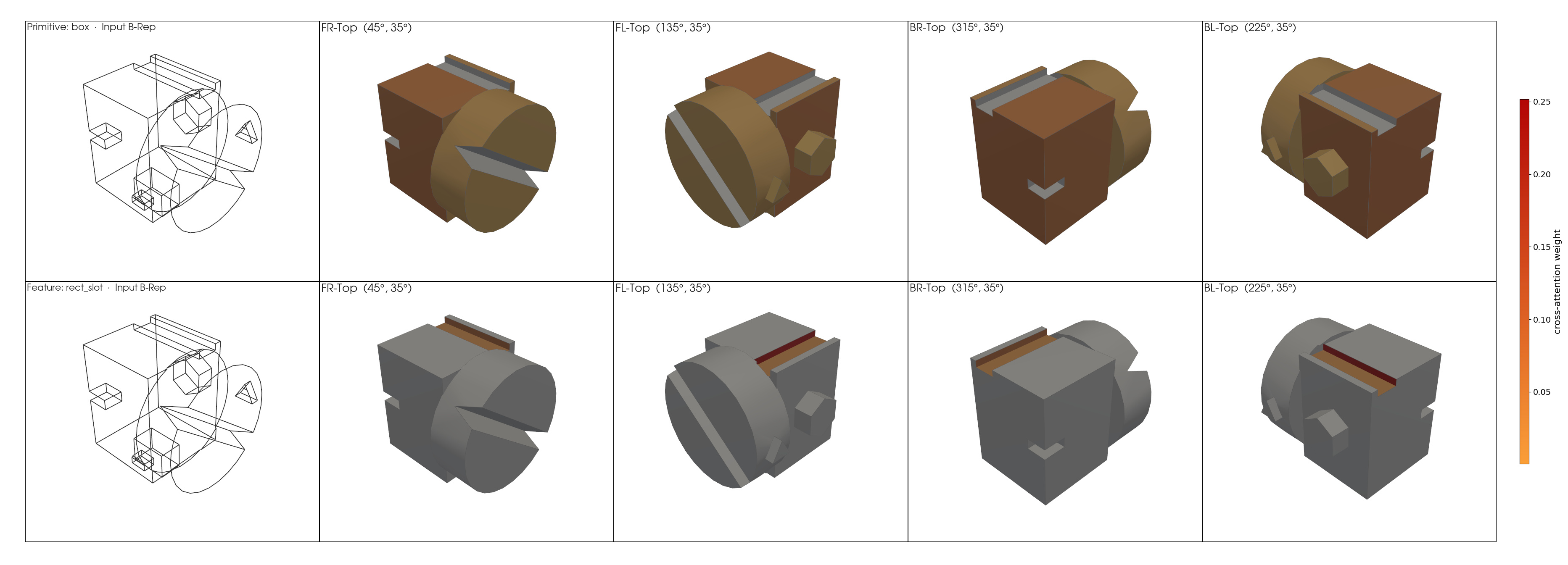}
\caption{Spatial distribution of decoder cross-attention for (a) a cylinder with a
triangular pocket, (b) twin boxes with a triangular groove and (c) a six-primitive,
four-feature part. In each sample the upper row is the first primitive step and the
lower row the first feature step, column 0 is the input wireframe, and the remaining
four columns view the same distribution from four oblique angles. Red marks the
highest weight and grey unattended faces; each sample uses its own colour scale.}
\label{fig:attention}
\end{figure*}

\begin{figure*}[!t]
\centering
\begin{subfigure}{0.56\textwidth}
\centering
\includegraphics[width=\linewidth]{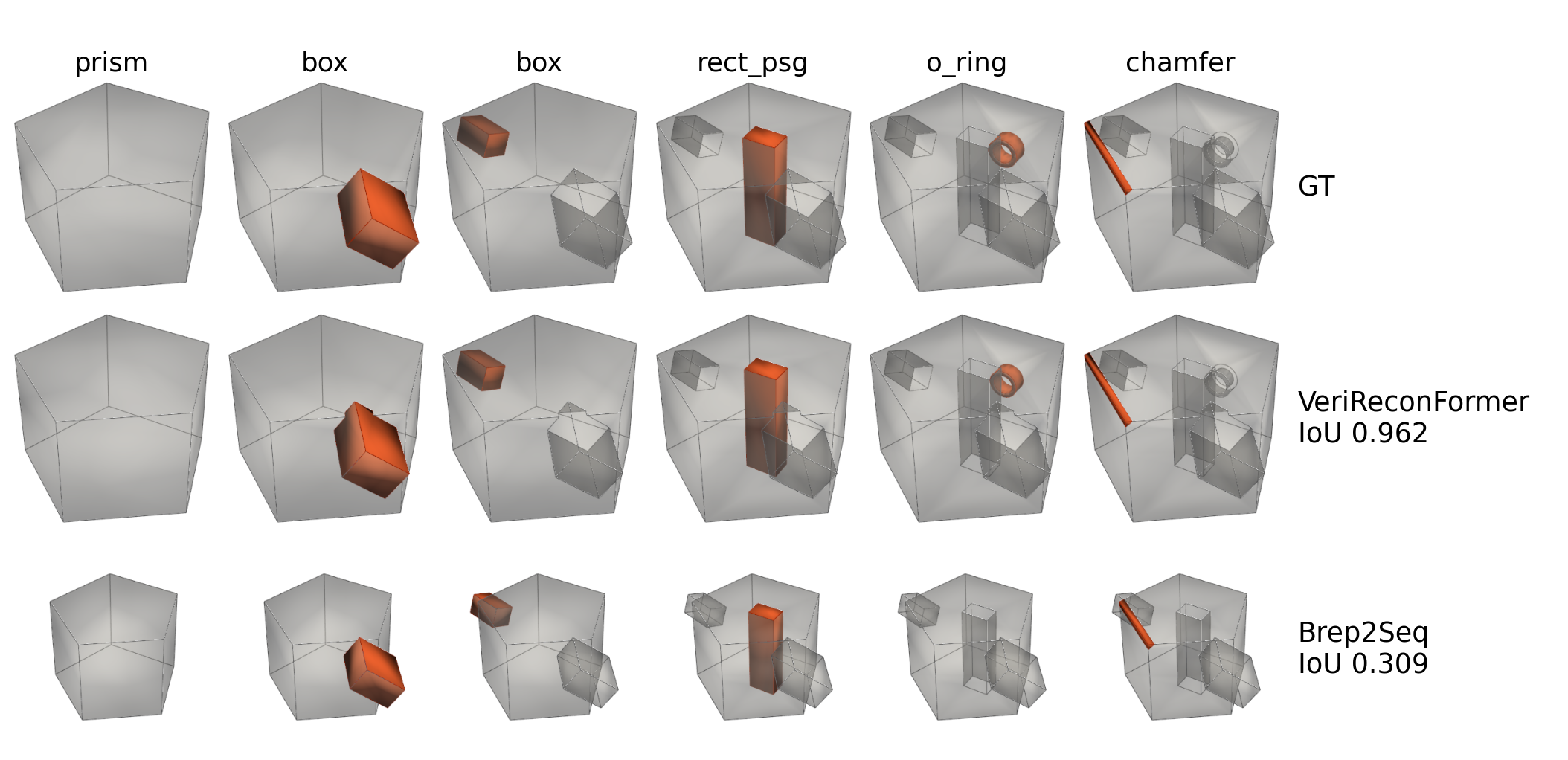}
\caption{Operations that construct no geometry.}
\label{fig:comparison:a}
\end{subfigure}

\vspace{2pt}

\begin{subfigure}{0.56\textwidth}
\centering
\includegraphics[width=\linewidth]{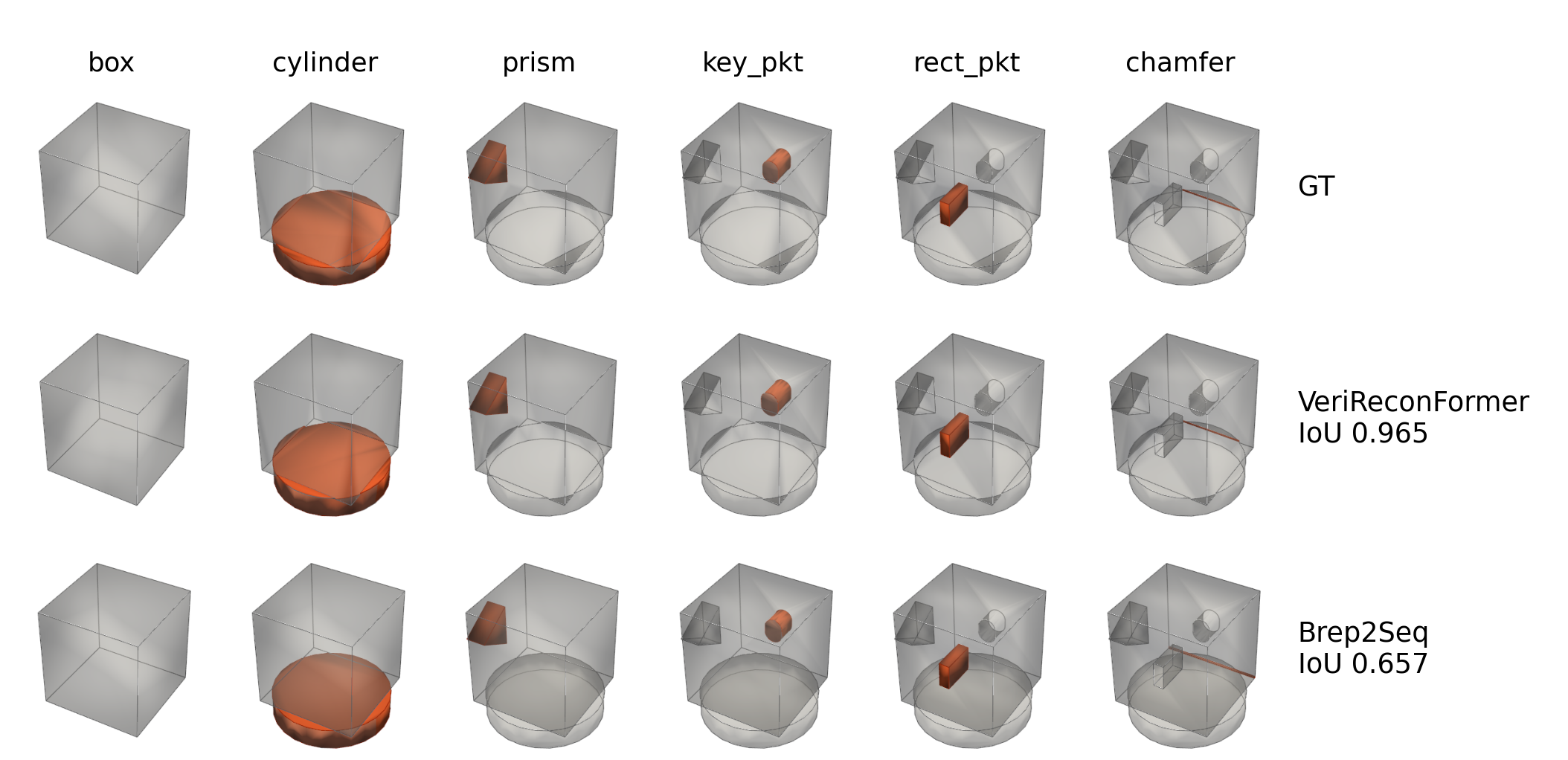}
\caption{Primitive position offset.}
\label{fig:comparison:b}
\end{subfigure}

\vspace{2pt}

\begin{subfigure}{0.56\textwidth}
\centering
\includegraphics[width=\linewidth]{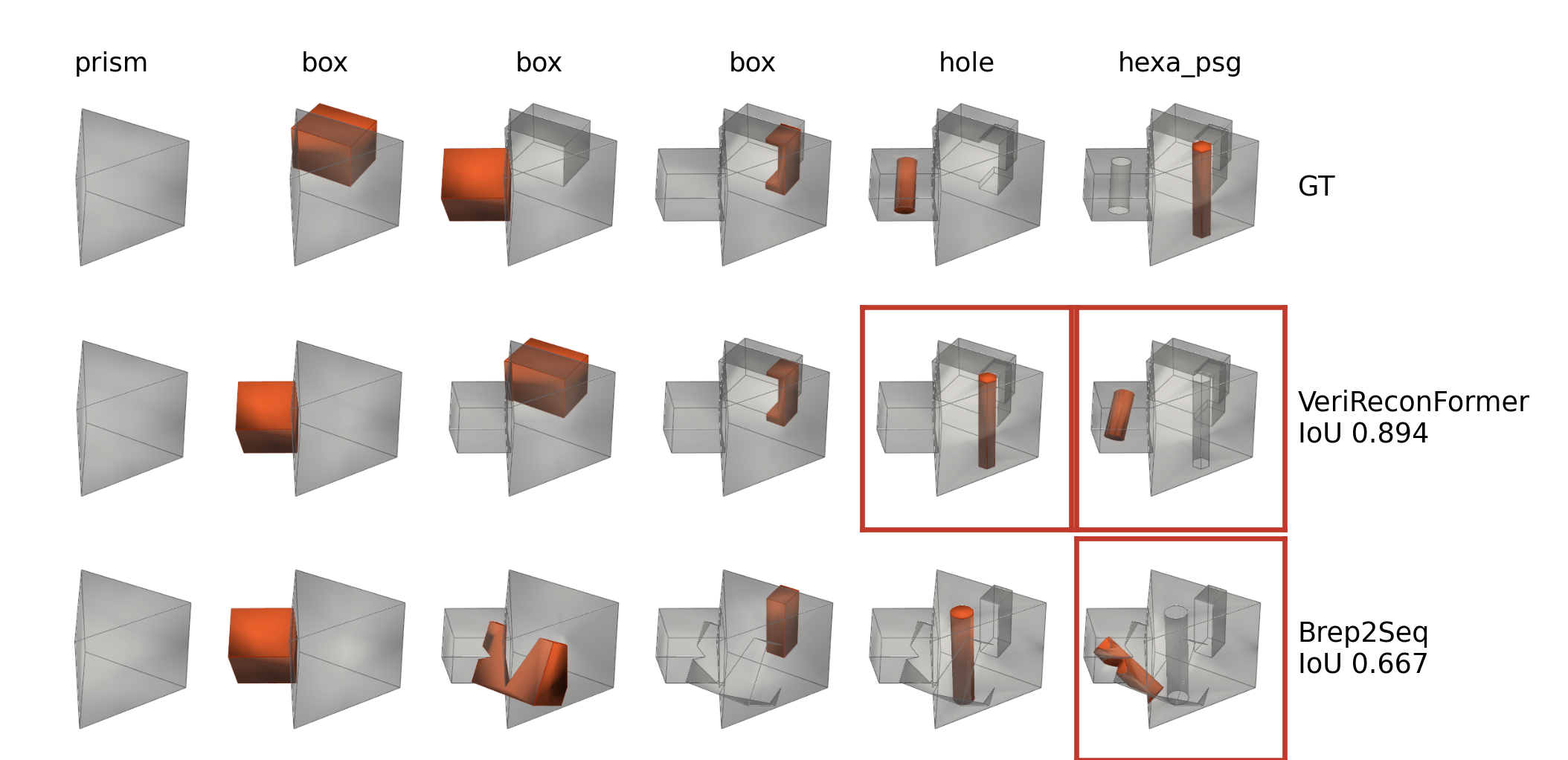}
\caption{Sequence error, with steps whose operation name differs from ground truth
boxed in red.}
\label{fig:comparison:c}
\end{subfigure}
\caption{Per-operation reconstruction by VeriReconFormer and Brep2Seq. The three rows
of each subfigure are ground truth, VeriReconFormer and Brep2Seq; each column is the
shape after operation $i$, headed by its type. All panels share one camera, the main
body is translucent, and orange marks the geometry added or removed at that step. In
(a) both models emit the same sequence, so the gap is geometric alone: the
\texttt{o\_ring} step of Brep2Seq builds nothing, while the same step adds the ring
in the other two rows.}
\label{fig:comparison}
\end{figure*}

The factorial design supports three conclusions.

Geometric biases are the main source of gain. Enabling them alone raises sequence
match by 4.31 points and IoU-3D by 1.36 points at effect sizes $d_z$ of 0.11 to
0.15, with paired $t$ values of 25.06, 19.77 and $-18.15$ at $p<10^{-72}$, and the
geometric-only variant already matches the both variant to within 0.3 points on
both metrics. The mesh contributes significantly but modestly, raising sequence
match by 1.82 points and IoU-3D by 0.27 at $d_z$ of 0.02 to 0.06, about a fifth of
the geometric effect, because the absolute position it supplies overlaps heavily
with the distance and angle biases. Adding the mesh on top of the biases improves
geometry without improving the sequence: IoU-3D rises by 0.28 points and Chamfer
distance falls by 0.00042, both significant, while sequence match falls by 0.26
points at $p = 0.071$. The mesh therefore acts on spatial localisation without
changing the model's judgement of which sequence to generate.

Cross-probes examine whether the two paths of the dual-stream representation
genuinely divide their labour. With the encoder frozen, a ridge-regression linear
probe is attached to each of the pooled $\mathbf{z}_p$ and $\mathbf{z}_f$ to
predict the first primitive operation type and the contained feature type of the
part, under 5-fold cross-validation on the 5,298 parts of the test set that
contain exactly one family-C feature. Diagonal advantage is defined as the sum of
the advantage of $\mathbf{z}_p$ over $\mathbf{z}_f$ on the primitive task and
that of $\mathbf{z}_f$ over $\mathbf{z}_p$ on the feature task.
Table~\ref{tab:crossprobe} reports all four arms. In the baseline the primitive
probe on $\mathbf{z}_p$ reaches 0.87 and the feature probe on $\mathbf{z}_f$ 0.79,
for a diagonal advantage of $+0.60$; adding the encoder-side priors raises this to
$+0.69$, the memory bank leaves it at $+0.70$, and the full model reaches $+0.76$,
the feature probe on $\mathbf{z}_f$ alone rising from 0.79 to 0.93. All four arms
are diagonally dominant, which shows that the two outputs of the shared encoder
carry information at different scales, and the $+0.60$ of the baseline, whose head
is symmetric, shows that most of the division comes from the decorrelation
constraint of the margin-relaxed loss. The increment of the full model
concentrates on the feature path, where the feature probe on $\mathbf{z}_f$ rises
from 0.79 to 0.93, consistent with the mechanism in which the asymmetric head
turns $\mathbf{z}_p$ into an expand--compress structure and the difference loss,
to maintain decorrelation, forces $\mathbf{z}_f$ to carry more feature-specific
information.

\begin{table}[htbp]
\centering
\caption{Cross-probe accuracy on the 5,298 test parts that contain exactly one
family-C feature. P denotes the primitive task and F the feature task; the last
column is the sum of the two diagonal advantages.}
\label{tab:crossprobe}
\footnotesize
\begin{tabular}{@{}lccccc@{}}
\toprule
Variant & P, $\mathbf{z}_p$ & P, $\mathbf{z}_f$ & F, $\mathbf{z}_p$ & F, $\mathbf{z}_f$ & Diag. \\
\midrule
Baseline      & 0.867 & 0.726 & 0.324 & 0.785 & $+0.603$ \\
Mesh + priors & 0.892 & 0.711 & 0.285 & 0.794 & $+0.689$ \\
\quad + memory & 0.885 & 0.730 & 0.290 & 0.830 & $+0.695$ \\
Full          & \textbf{0.903} & \textbf{0.756} & \textbf{0.320} & \textbf{0.934} & $\mathbf{+0.762}$ \\
\bottomrule
\end{tabular}
\end{table}

\subsection{Cross-Dataset Generalization}\label{sec:crossdataset}

We transfer all three models to DeepCAD and MFCAD++ without fine-tuning.
Their labels do not provide reference sequences in the VeriBRep vocabulary.
We compare geometry after normalising each solid to a maximum edge length
of 2. Table~\ref{tab:cross} reports IoU and Chamfer distance over samples with
defined scores, together with the reconstruction failure rate.

On DeepCAD, UV-Net and VeriReconFormer have nearly equal conditional IoU,
but UV-Net excludes 7.64\% of inputs that produce an empty reconstruction.
Assigning these failures zero IoU and multiplying the conditional means by
their coverage gives approximate all-input IoUs of 0.2412 for VeriReconFormer,
0.2283 for Brep2Seq and 0.2234 for UV-Net, using the rounded table entries.
Brep2Seq has the lowest conditional Chamfer distance. On MFCAD++, failure
rates are below 0.2\% for all three models, and UV-Net leads on both
geometric metrics.

DeepCAD uses sketch-and-extrude commands, while the models predict a fixed
set of primitives and machining features. This vocabulary mismatch may
contribute to the lower IoU. Differences in the input geometry distribution
and operation complexity may also contribute. In the DeepCAD evaluation of
VeriReconFormer, samples with at least one unsuccessful feature operation
average 0.1947 IoU, compared with 0.3060 for the remaining samples.

Reconstruction failure rate is the share of samples whose B-Rep construction
returns empty and which can enter no geometric metric. Reconstruction validity
rate requires a single watertight three-dimensional manifold solid with no
degenerate edges or zero-area faces, whose face boundary loops are formed by
correctly ordered co-edges and whose inner loops do not self-intersect. The metric
falls sharply with the primitive count $k$, since unions are applied in order and
the result stays connected only when each new primitive intersects the current
solid, so that the validity rate of a $k$-primitive sample is roughly the
single-primitive rate multiplied by the single-union success rate raised to the
power $k-1$.
Because the three models have different $k$ distributions, the metric is
standardised directly by $k$ against the pooled distribution of all three,
samples emitting no primitive being construction failures and excluded from the
standardisation.

\begin{table*}[htbp]
\centering
\caption{Zero-shot cross-dataset reconstruction. IoU and Chamfer distance are means over defined scores.}
\label{tab:cross}
\begin{tabular}{llccccc}
\toprule
Dataset & Model & Failure rate $\downarrow$ & IoU-3D $\uparrow$ & CD $\downarrow$ & Validity rate $\uparrow$ & Standardised validity $\uparrow$ \\
\midrule
DeepCAD & VeriReconFormer & \textbf{0.16\%} & 0.2416 & 0.1547 & \textbf{71.88} & 72.12 \\
DeepCAD & Brep2Seq & 0.22\% & 0.2288 & \textbf{0.1241} & 71.53 & 68.59 \\
DeepCAD & UV-Net & 7.64\% & \textbf{0.2419}$^{\dagger}$ & 0.1317$^{\dagger}$ & 70.83 & \textbf{79.87}$^{\ddagger}$ \\
MFCAD++ & VeriReconFormer & 0.18\% & 0.5391 & 0.0628 & 83.35 & 79.46 \\
MFCAD++ & Brep2Seq & \textbf{0.02\%} & 0.5143 & 0.0589 & 71.08 & 77.10 \\
MFCAD++ & UV-Net & 0.06\% & \textbf{0.5487} & \textbf{0.0562} & \textbf{85.28} & \textbf{85.54} \\
\bottomrule
\end{tabular}

\vspace{4pt}
\parbox{0.92\textwidth}{\footnotesize $^{\dagger}$ Covers 92.36\% of samples.
$^{\ddagger}$ Denominator excludes empty outputs. Chamfer distance uses per-model
normalisation to a maximum edge length of 2 and is comparable only within this
table.}
\end{table*}

\subsection{Training Dynamics and Error Structure}\label{sec:diagnostics}

Figure~\ref{fig:traincurves} traces the optimisation of the million-scale model.
Both cross-entropy terms fall steeply over the first ten epochs and then flatten,
the length term settles within five, and the two regularisers start at their
highest and decay as the two streams take up their respective roles. Validation
loss reaches its minimum of 6.98 at epoch 25 and drifts upward afterwards while the
training losses keep decreasing, and training stops at epoch 37. The four
validation accuracies follow the same schedule with different plateaus: primitive
command and parameter accuracy are settled by epoch 10, whereas feature parameter
accuracy, the hardest of the four, keeps improving until about epoch 20.

Figure~\ref{fig:confusion} asks where the remaining error comes from, over 20,000
test samples and 129,871 aligned positions. The matrix is close to diagonal, the
overall positional type accuracy being 98.60\%, and the mass that leaves the
diagonal is not scattered. Among primitives, cone falls to box in 4.6\% of its
occurrences and sphere in 3.8\%, although sphere is rare enough at 80 occurrences
that the latter rests on three samples; prism falls to box in 1.0\%. The confusion
follows frequency, since box dominates the seed distribution. Among features the
error stays inside the family: the rectangular, triangular and circular slots
exchange with one another, pockets with pockets, and the step variants with the
step variants, while almost no mass crosses between families. Per-class recall is
lowest for cone at 93.5\%, then sphere at 95.0\% and the triangular side step at
96.2\%.

\subsection{Qualitative Analysis}\label{sec:qualitative}

Two visualisations complement the metrics: the faces the decoder attends to at
each step, and a frame-by-frame comparison with Brep2Seq.


Figure~\ref{fig:attention} shows that primitive queries attend to body-defining
faces, such as the cylinder wall and caps, whereas feature queries concentrate on
the machining region, such as the pocket, groove walls or slot. The spatial extent
of attention therefore changes with the operation.

Figure~\ref{fig:comparison} illustrates three failure modes. In panel~(a), both
models recover the command sequence, but the Brep2Seq \texttt{o\_ring} operation
constructs no geometry, yielding an IoU of 0.309. In panel~(b), a downward shift of
the Brep2Seq cylinder propagates to later cuts, reducing IoU from 0.965 to 0.657.
In panel~(c), Brep2Seq repeats a hole and omits the hexagonal passage, while
VeriReconFormer predicts the correct operation types but reverses the last two
steps. These cases distinguish invalid geometry, propagated parameter error and
sequence error.

\section{Conclusion}\label{sec:conclusion}

VeriReconFormer reconstructs editable CAD sequences from B-Reps using geometric
attention priors, primitive--feature decoupling and length-aware decoding. The
geometric biases improve sequence matching, the mesh improves localisation, and
the length head reduces over-generation. At comparable model sizes,
VeriReconFormer leads Brep2Seq by 5.45 percentage points in sequence match on
VeriBRep. Cross-vocabulary transfer remains difficult for all three evaluated
models.

VeriBRep does not cover operations such as sweep and loft. The model assumes
closed manifold inputs and computes geometric biases during preprocessing.
Future work will extend the operation vocabulary and support interactive editing
of intermediate modelling steps.


\FloatBarrier

\end{document}